\documentclass[11pt]{article}

\usepackage{graphicx,amsmath,amsfonts,amssymb,amsthm,authblk,xcolor,fullpage,braket}
\usepackage{booktabs}
\usepackage{cite}
\usepackage{float}
\usepackage{microtype}
\usepackage[colorlinks=true,linkcolor=red!70!black,citecolor=green!45!black,urlcolor=blue!65!black]{hyperref}
\usepackage[capitalize]{cleveref}
\usepackage[title]{appendix}
\usepackage[labelfont=bf]{caption}

\crefformat{equation}{(#2#1#3)}
\Crefformat{equation}{(#2#1#3)}
\crefname{section}{\S}{\S\S}
\Crefname{section}{\S}{\S\S}

\newtheorem{theorem}{Theorem}
\newtheorem{proposition}[theorem]{Proposition}
\newtheorem{lemma}[theorem]{Lemma}

\theoremstyle{definition}

\theoremstyle{remark}

\title{Low-Weight Codewords as a Shared Resource for Decoded Quantum Interferometry and Classical Optimization}

\author[1]{Yair Be'ery}
\author[2]{Sergei V. Isakov}
\author[3]{Nir Weinberger}
\author[1]{Ohad Aharon}
\author[1]{Ishay Be'ery}
\author[1]{Tomer Raviv}
\author[1]{Eliran Elisha}
\author[2]{Stephen P. Jordan\thanks{Corresponding author: \href{mailto:stephenjordan@google.com}{\texttt{stephenjordan@google.com}}}}

\affil[1]{\small{School of Electrical Engineering, Tel Aviv University, Tel Aviv 6997801, Israel}}
\affil[2]{\small{Google Quantum AI, Venice, California 90291, USA}}
\affil[3]{\small{Technion, Israel Institute of Technology, Haifa 3200004, Israel}}

\date{}

\begin{document}
\maketitle

\begin{abstract}
Decoded quantum interferometry (DQI) reduces max-XORSAT optimization to decoding a dual linear code. As the matrix defining the optimization problem and its dual decoding problem becomes denser, both problems typically become harder. However, it was shown by Bossert and Hergert in 1986 that one can decode a code with dense parity check matrices at relatively high error rate given knowledge of low-Hamming weight codewords of its dual. Here, we investigate whether DQI, using BH decoding, can achieve quantum advantage in this scenario. Although we wish to address algebraically unstructured problems, we use BCH codes as our test case, because the algebraic structure of the codes makes it computationally feasible for us to find the necessary low Hamming weight codewords. Subsequently, our DQI algorithm and the classical optimization heuristics that we compete it against make no further use of the algebraic structure of the BCH codes; they only exploit the list of low weight codewords. We find that DQI with Bossert--Hergert decoding is able in some cases to surpass the satisfaction fraction achieved by simulated annealing with standard single bit flip moves. However, it does not surpass Prange's algorithm. Furthermore, we show that the low weight codewords can be used as cluster moves in simulated annealing, and a cluster-move-assisted simulated annealing heuristic outperforms both single bit flip simulated annealing and DQI. To further improve the performance of DQI we develop a variant of BH decoding assisted by beam search, and we introduce a refinement of DQI in which the DQI polynomial is specifically optimized to exploit the observed success rate of a decoder as a function of error Hamming weight. Although neither of these improvements suffice to yield quantum advantage in our test cases, they should be of independent interest.
\end{abstract}

\section{Introduction}
\label{sec:introduction}

Decoded quantum interferometry (DQI) uses a quantum Fourier transform to reduce certain classical optimization problems to classical decoding problems \cite{JordanEtAl2025DQI}. For max-XORSAT, a binary matrix $B$ specifies both the constraints of the optimization problem and a pair of dual linear codes. The optimization problem is nearest-codeword search in one code, while DQI requires decoding errors in its dual code.

Both these tasks can be aided by a list of low-weight codewords. For the decoding problem, the Bossert--Hergert (BH) algorithm uses the codewords as redundant parity checks \cite{BossertHergert1986,BossertSchulzBitzer2022}. For the optimization problem, the same codewords define \emph{cluster moves} for classical optimization: adding one codeword to the residual changes only a small number of constraints, even when the corresponding change in the assignment involves many variables. In this paper, we compare the performance of direct optimization vs. optimization based on DQI assuming  both algorithms are given the same list.

Concretely, our main decoder is a bounded beam extension of the BH decoding algorithm. A beam search retains several candidate flip sequences at each step. We rank candidates using short greedy continuations, called \emph{rollouts}, so that the search can retain a promising sequence even when its immediate score is unfavorable. Rollouts are an established way to improve a heuristic by using it to evaluate partial solutions \cite{BertsekasTsitsiklisWu1997}. Beam search has also been used for decoding with belief-propagation guidance \cite{YeWeckerDelfosse2025}. Here we use BH scores and greedy continuations to decode with supplied redundant checks, whereas serial BH decoding serves as the baseline. The full procedure, including the check weighting used for a pool with several codeword weights, is specified in Subsection~\ref{subsec:bit-flipping} and Appendix~\ref{app:beam-decoder}.

We use BCH codes as our problem instance in order to obtain finite examples with large, certifiable pools of low-weight codewords. Once these pools have been constructed, the decoder and the classical optimizers use only the binary matrices and supplied codewords, but do not make any further use of algebraic structure of the BCH code. Consequently, while our experiments  do not establish performance on an ensemble of random dense codes, they examine general algorithms, based  on particular algebraic code resources.

Table~\ref{tab:method-comparison} provides the main results. Beam-DQI achieves a lower mean residual than single-bit simulated annealing in all four configurations, whereas serial BH-DQI does so in two. On the three single-weight pools, beam reduces the residual by $7.6$--$12.0$ constraints. The reduction of $23.9$ constraints on the mixed pool includes both beam search and check weighting. On $[255,163]$, the beam decoder allows $128$ rounds of serial fallback, compared with $32$ rounds for standalone serial BH. The improvements therefore reflect differences between complete decoder configurations. Nonetheless, classical cluster greedy search and cluster simulated annealing achieve lower residuals in every configuration. We also compare against Prange's information-set method \cite{Prange1962}, which uses generic linear algebra without the supplied resource of low-weight codewords. With a fixed budget of one information-set trial per constraint, Prange outperforms beam-DQI in all four configurations. Cluster annealing gives the lowest mean residuals at length $255$, while Prange gives the lowest at length $511$. The single-bit results use the systematic basis specified in Section~\ref{subsec:bch-resource}.

\begin{table}[htbp]
 \centering
 \caption{Mean number of unsatisfied constraints for DQI with beam or serial BH decoding, Prange information-set optimization, and classical local search. Lower values are better. In $[m,k,\geq d]$, $m$ is the block length, $k$ the dimension, and $d$ a lower bound on the minimum distance. DQI residuals are conditioned on successful postselection; probabilities and sampling intervals are given in Table~\ref{tab:dqi-evaluation}. Beam uses cutoffs $36$, $16$, $38$, and $38$, while serial BH uses $36$, $16$, $72$, and $72$. On the full capped pool, beam also uses check-weight multipliers. Prange uses $m$ information sets and no supplied low-weight codewords; its intervals and local computational cost are given in \cref{tab:prange-comparison,tab:prange-timing}. Single-bit methods use the systematic basis specified in Section~\ref{subsec:bch-resource}. DQI and the cluster methods receive the same codeword pool. The methods are compared at their stated work budgets.}
 \label{tab:method-comparison}
 \footnotesize
 \setlength{\tabcolsep}{4pt}
 \resizebox{\linewidth}{!}{%
 \begin{tabular}{lccccccc}
  \toprule
  Instance & \shortstack{Beam\\DQI} & \shortstack{Serial BH\\DQI} & Prange & \shortstack{Bit-flip\\SA} & \shortstack{Cluster\\SA} & \shortstack{Bit-flip\\greedy} & \shortstack{Cluster\\greedy} \\
  \midrule
  $C^\perp=[255,91,\geq51]$ & $47.665$ & $55.284$ & $32.196$ & $60.939$ & $30.172$ & $112.911$ & $35.203$ \\
  $C^\perp=[255,163,\geq25]$ & $75.951$ & $83.600$ & $63.557$ & $78.565$ & $58.726$ & $109.686$ & $62.067$ \\
  \shortstack[l]{$C^\perp=[511,184,\geq91]$\\(weight-32 checks)} & $139.881$ & $151.919$ & $71.479$ & $159.751$ & $99.553$ & $233.475$ & $115.115$ \\
  \shortstack[l]{$C^\perp=[511,184,\geq91]$\\(full capped checks)} & $140.101$ & $164.024$ & $71.479$ & $159.751$ & $104.766$ & $233.475$ & $114.725$ \\
  \bottomrule
 \end{tabular}}
\end{table}

\begin{table}[htbp]
 \centering
 \caption{BCH decoding codes and supplied low-weight-codeword pools. The column $\dim C$ gives the dimension of the dual optimization code. Shared pool lists the number of codewords, with their Hamming weights in parentheses. Pool span is the dimension of their span, and check degree is the number of supplied checks containing each coordinate. The final columns give the largest evaluated Hamming shell for beam and serial BH, respectively. Each DQI polynomial is supported within its decoder's evaluated range.}
 \label{tab:code-resource}
 \footnotesize
 \setlength{\tabcolsep}{4pt}
 \resizebox{\linewidth}{!}{%
 \begin{tabular}{lcccccc}
  \toprule
  Decoding code & $\dim C$ & Shared pool & Pool span & Check degree & Beam cutoff & BH cutoff \\
  \midrule
  $C^\perp=[255,91,\geq51]$ & $164$ & $120{,}360$ ($20$) & $164$ & $9{,}440$ & $36$ & $36$ \\
  $C^\perp=[255,163,\geq25]$ & $92$ & $145{,}860$ ($48$) & $84$ & $27{,}456$ & $16$ & $16$ \\
  $C^\perp=[511,184,\geq91]$ (weight-32 checks) & $327$ & $13{,}797$ ($32$) & $255$ & $864$ & $38$ & $72$ \\
  $C^\perp=[511,184,\geq91]$ (full capped checks) & $327$ & $124{,}173$ ($32,58,60$) & $327$ & $13{,}590$ & $38$ & $72$ \\
  \bottomrule
 \end{tabular}}
\end{table}

The DQI algorithm is based on a polynomial that should be chosen for the decoder actually used. In \cite{JordanEtAl2025DQI,gao2026hidden}, DQI performance was analyzed in terms of the error rate on each Hamming shell, the set of error vectors of a given Hamming weight. In this paper, we refine this idea, and express average performance in terms of shellwise success probabilities and the joint success probabilities of adjacent shells, and optimize the coefficients through a generalized eigenvalue problem.  The coefficients are selected on one sample and evaluated on an independent sample. Retaining serial BH as a baseline also shows why adapting the polynomial coefficients to the decoder matters when a decoder fails on many of the outer shells.

The same analysis results in a lower bound on the expected number of unsatisfied constraints achievable by any decoder at a fixed cutoff. At all four beam cutoffs, this perfect-decoder bound remains above the residual attained by classical cluster greedy search. On the length-$255$ examples, beam comes within $2.1$ constraints of the bound. Thus the classical comparison at these cutoffs cannot be reversed by further improvements to decoding alone. Section~\ref{subsec:bound-results} gives the numerical bounds and separates this statement from what might be possible at larger cutoffs.

Our comparison concerns solution quality on finite instances, with DQI conditioned on successful decoder postselection. We report local classical runtimes separately from solution quality. The results establish improvements over serial BH within DQI, while both generic information-set search and direct classical use of the supplied codewords remain stronger on these instances. We do not estimate reversible-decoder circuit costs or establish a quantum runtime advantage.

\vspace{\baselineskip}
\noindent\textbf{Data availability:} The code and summary data accompanying this paper are available as ancillary files on arXiv.

\section{DQI for max-XORSAT}
\label{sec:dqi}

\subsection{Review of DQI}
\label{subsec:codes}

An instance of max-XORSAT is specified by $B\in\mathbb{F}_2^{m\times n}$ and $\mathbf{v}\in\mathbb{F}_2^m$. We write $\mathbf{b}_i\in\mathbb{F}_2^n$ for row $i$ of $B$ and $v_i$ for the $i$th component of $\mathbf{v}$. A choice of $\mathbf{x} \in \mathbb{F}_2^n$ renders the $i$th max-XORSAT constraint satisfied if $\mathbf{b}_i\cdot \mathbf{x}=v_i$, and unsatisfied if $\mathbf{b}_i\cdot \mathbf{x} \neq v_i$. In our experiments the number of constraints $m$ exceeds the number of variables $n$ and so it is possible there is no assignment to the variables $\mathbf{x} \in \mathbb{F}_2^n$ such that all constraints are satisfied. The max-XORSAT problem is to minimize the number of unsatisfied constraints, which can be written as
\begin{equation}
 |B\mathbf{x}-\mathbf{v}|,
 \label{eq:residual-objective}
\end{equation}
where $|\cdot|$ denotes Hamming weight. Since subtraction and addition coincide over $\mathbb{F}_2$, we will sometimes write the residual as $B\mathbf{x}+\mathbf{v}$.

The two codes associated with $B$ are $C=\operatorname{im}B$ and $C^\perp=\ker B^T$. That is,
\begin{equation}
  \label{eq:two-codes}
  C = \{ B \mathbf{x} : \mathbf{x} \in \mathbb{F}_2^n \} \quad \mathrm{and} \quad C^\perp = \{ \mathbf{d} \in \mathbb{F}_2^m : B^T \mathbf{d} = \mathbf{0} \}.
\end{equation}
The objective in \eqref{eq:residual-objective} shows that max-XORSAT is the nearest-codeword problem
\begin{equation}
 \min_{\mathbf{x}\in\mathbb{F}_2^n}|B\mathbf{x}-\mathbf{v}|
 =\min_{\mathbf{c}\in C}|\mathbf{c}-\mathbf{v}|.
 \label{eq:nearest-codeword}
\end{equation}
DQI uses a quantum Fourier transform to reduce this nearest-codeword problem on $C$ to a bounded-distance decoding problem on $C^\perp$. More precisely, for an error $\mathbf{y}\in\mathbb{F}_2^m$ of weight at most $\ell$, the decoder is asked to recover $\mathbf{y}$ from the syndrome $B^T\mathbf{y}$. The same matrix $B$ thus defines the original optimization landscape and the decoding problem used by the quantum algorithm. In the ideal case of a decoder that succeeds on every error of weight at most $\ell$, increasing $\ell$ improves the expected DQI solution quality according to the exact finite-size spectral formula reviewed below and, asymptotically, the semicircle law of \cite{JordanEtAl2025DQI}. For an imperfect decoder, the result depends more finely on which errors are decoded correctly, as shown in Section~\ref{sec:imperfect-dqi}. Appendix~\ref{subsec:dqi-procedure} summarizes the DQI state preparation and the decoder-postselection step relevant to this paper.

\subsection{Exact finite-size DQI with a perfect decoder}
\label{subsec:ideal-dqi}

In the ideal case that one has a decoder achieving success on all errors of Hamming weight at most $\ell$, the expected value of the max-XORSAT objective attained by DQI is determined by the $(\ell+1)\times(\ell+1)$ tridiagonal matrix $A^{(m,\ell,0)}$ introduced in \cite{JordanEtAl2025DQI}. Indexing rows and columns by $k,k' \in \{0,\ldots,\ell\}$, its entries are
\begin{equation}
 A^{(m,\ell,0)}_{k,k'}=
 \begin{cases}
 \sqrt{(k+1)(m-k)}, & k'=k+1,\\
 \sqrt{k(m-k+1)}, & k'=k-1,\\
 0, & \text{otherwise}.
 \end{cases}
 \label{eq:ideal-dqi-matrix}
\end{equation}
Let $\lambda_{\max}(A^{(m,\ell,0)})$ denote its largest eigenvalue. With perfect decoding through weight $\ell$, the optimal target-independent polynomial gives the following expected number of unsatisfied constraints, averaged over uniformly random targets $\mathbf v\in\mathbb F_2^m$ and the DQI measurement outcomes
\begin{equation}
 E_{\mathrm{DQI}}^{\mathrm{ideal}}(m,\ell)
 =\frac{m-\lambda_{\max}(A^{(m,\ell,0)})}{2}.
 \label{eq:ideal-dqi-energy}
\end{equation}
In the limit in which $m$ and $\ell$ grow with $\ell/m$ fixed at a value at most $1/2$, the semicircle law of \cite{JordanEtAl2025DQI} is the asymptotic formula
\begin{equation}
 E_{\mathrm{DQI}}^{\mathrm{ideal}}(m,\ell)
 =\frac{m}{2}-\sqrt{\ell(m-\ell)}+o(m).
 \label{eq:semicircle}
\end{equation}
All finite-size numerical comparisons in this paper use \eqref{eq:ideal-dqi-energy} rather than the asymptotic approximation in \eqref{eq:semicircle}.

\section{Optimizing DQI for Imperfect Decoders}
\label{sec:imperfect-dqi}

The coefficients that optimize DQI under perfect decoding need not be well matched to an imperfect decoder. A perfect-decoder polynomial can place substantial weight on outer Hamming shells where the actual decoder almost always fails. We therefore seek both an exact expression for average DQI performance with a fixed decoder and a principled way to choose the coefficients $w_0,\ldots,w_\ell$ for that decoder. The original DQI analysis provides a decoder-dependent matrix expression \cite{JordanEtAl2025DQI}, and its exact average over uniformly random binary targets is stated in \cite[Eq.~(14)]{gao2026hidden}. We write this expression in terms of shell and adjacent-error success probabilities and use it to select coefficients through a tridiagonal generalized eigenvalue problem.

Let $\operatorname{Dec}(\cdot)$ denote a deterministic syndrome decoder $D$ independent of the target $\mathbf v$. For the shell at Hamming weight $k$, define the set of errors decoded correctly by
\begin{equation}
 D_k=\left\{\mathbf{y}\in\mathbb{F}_2^m:|\mathbf{y}|=k,\ \operatorname{Dec}(B^T\mathbf{y})=\mathbf{y}\right\}.
 \label{eq:correctable-shell}
\end{equation}
Write
\begin{equation}
 N_k=\binom{m}{k}
 \qquad\text{and}\qquad
 q_k=\frac{|D_k|}{N_k}.
 \label{eq:shell-success}
\end{equation}
Thus $q_k$ is the probability of correct decoding for a uniformly random weight-$k$ error. For consecutive shells, define
\begin{equation}
 a_k=\left|\left\{(\mathbf{y},i):\mathbf{y}\in D_k,\ (\mathbf{y})_i=0,\ \mathbf{y}+\mathbf{e}_i\in D_{k+1}\right\}\right|.
 \label{eq:adjacent-correct-count}
\end{equation}
The quantity $a_k$ counts hypercube edges whose lower and upper endpoints are both decoded correctly. Let
\begin{equation}
 Q_D^{(m,\ell)}=\operatorname{diag}(q_0,q_1,\ldots,q_\ell),
 \label{eq:Q-matrix}
\end{equation}
and let $A_D^{(m,\ell)}$ be the symmetric tridiagonal matrix with zero diagonal and off-diagonal entries
\begin{equation}
 \left(A_D^{(m,\ell)}\right)_{k,k+1}
 =\left(A_D^{(m,\ell)}\right)_{k+1,k}
 =\frac{a_k}{\sqrt{N_kN_{k+1}}}.
 \label{eq:decoder-matrix}
\end{equation}

\begin{theorem}[Average decoder-aware DQI]
\label{thm:decoder-aware-dqi}
Let $\mathbf{v}$ be uniformly distributed over $\mathbb{F}_2^m$, and let $\mathbf{w}=(w_0,\ldots,w_\ell)^T\in\mathbb{R}^{\ell+1}$ be a fixed coefficient vector for the DQI polynomial in the elementary-symmetric basis used in \cite{JordanEtAl2025DQI}, not depending on $\mathbf{v}$. Suppose $\mathbf{w}^TQ_D^{(m,\ell)}\mathbf{w}>0$. Conditioned on successful decoder postselection, the expected number of unsatisfied constraints, averaged over $\mathbf{v}$, is
\begin{equation}
 E_{\mathrm{DQI}}^D(m,\ell;\mathbf{w})
 =\frac{1}{2}\left(
 m-\frac{\mathbf{w}^TA_D^{(m,\ell)}\mathbf{w}}
 {\mathbf{w}^TQ_D^{(m,\ell)}\mathbf{w}}
 \right).
 \label{eq:decoder-fixed-energy}
\end{equation}
Consequently, the coefficients that minimize the average residual solve the generalized eigenvalue problem
\begin{equation}
 A_D^{(m,\ell)}\mathbf{w}=\lambda Q_D^{(m,\ell)}\mathbf{w}.
 \label{eq:generalized-eigenproblem}
\end{equation}
Equivalently, after restricting to shells with $q_k>0$, define
\begin{equation}
 \widetilde A_D^{(m,\ell)}
 =\left(Q_D^{(m,\ell)}\right)^{-1/2}
 A_D^{(m,\ell)}
 \left(Q_D^{(m,\ell)}\right)^{-1/2}.
 \label{eq:normalized-decoder-matrix}
\end{equation}
Then the optimized expected number of unsatisfied constraints is
\begin{equation}
 E_{\mathrm{DQI}}^D(m,\ell)
 =\frac{m-\lambda_{\max}(\widetilde A_D^{(m,\ell)})}{2}.
 \label{eq:decoder-aware-energy}
\end{equation}
If $\sum_{k=0}^{\ell}w_k^2=1$, then $\mathbf{w}^TQ_D^{(m,\ell)}\mathbf{w}$ is the probability of successful decoder postselection.
\end{theorem}

The proof is given in Appendix~\ref{app:imperfect-decoding}. The theorem directly leads to the following  coefficient selection procedure: First, estimate the entries of $Q_D^{(m,\ell)}$ and $A_D^{(m,\ell)}$, second, solve the generalized eigenvalue problem in \eqref{eq:generalized-eigenproblem} on shells with positive estimated success probability, and, finally, use its leading eigenvector as the DQI coefficient vector. This procedure adapts the polynomial to the decoder's actual correctable error patterns rather than to an idealized decoding radius.

To make practical use of Theorem~\ref{thm:decoder-aware-dqi} we need estimates of the shellwise decoding success rates $q_0,\ldots,q_\ell$ and the edge counts $a_0,\ldots,a_{\ell-1}$. The shellwise success rate $q_k$ can be estimated by carrying out $N$ independent decoder trials on uniformly random errors of weight $k$ and reporting the fraction that succeed. To estimate $a_k$, sample $\mathbf{y}$ uniformly from the weight-$k$ shell, sample $i$ uniformly from the zero coordinates of $\mathbf{y}$, and set $\mathbf{y}'=\mathbf{y}+\mathbf{e}_i$. Define
\begin{equation}
 p_k=\Pr\left[\mathbf{y}\in D_k\ \text{and}\ \mathbf{y}'\in D_{k+1}\right].
 \label{eq:joint-correct-probability}
\end{equation}
There are $N_k(m-k)$ directed edges from shell $k$ to shell $k+1$, so
\begin{equation}
 p_k=\frac{a_k}{N_k(m-k)}.
 \label{eq:joint-count-relation}
\end{equation}
With $N$ independent trials, the sample frequency for either probability $u=q_k$ or $u=p_k$ has standard error $\sqrt{u(1-u)/N}\leq 1/(2\sqrt{N})$. By \eqref{eq:joint-count-relation}, the standard error of the estimate of $a_k$ is $N_k(m-k)$ times that of the estimate of $p_k$.

The shellwise success probabilities $q_k$ determine the sizes of the correctable sets, whereas the off-diagonal couplings also depend on the edge counts $a_k$. Two decoders can therefore have the same success probability on every shell and nevertheless give different DQI objective values. Appendix~\ref{subsec:coherence} formalizes this distinction, and Appendix~\ref{subsec:black-box-estimation} derives the black-box estimators used in our experiments.

To show negative results regarding DQI, it is valuable to have a lower bound on the mean DQI residual that does not require estimating the full decoder correctable error patterns. Previous analyses gave lower bounds on solution quality in terms of the worst shellwise failure rate \cite{JordanEtAl2025DQI}. The following simpler converse bound is proven in Appendix~\ref{app:perfect-decoder-bound}.

\begin{proposition}[Perfect-decoder bound]
\label{prop:perfect-decoder-benchmark}
For every deterministic decoder $D$ and every cutoff $0\leq\ell\leq m$ with $q_k>0$ for some $k\leq\ell$,
\begin{equation}
 E_{\mathrm{DQI}}^D(m,\ell)
 \ge E_{\mathrm{DQI}}^{\mathrm{ideal}}(m,\ell).
 \label{eq:perfect-decoder-benchmark}
\end{equation}
Moreover, the ideal value is nonincreasing in $\ell$, so for $\ell<m$ we have
\begin{equation}
 E_{\mathrm{DQI}}^{\mathrm{ideal}}(m,\ell+1)
 \le E_{\mathrm{DQI}}^{\mathrm{ideal}}(m,\ell).
 \label{eq:ideal-monotonicity}
\end{equation}
\end{proposition}

If a classical method achieves mean residual $E_{\mathrm{cl}}$, we evaluate the exact finite-size curve in \eqref{eq:ideal-dqi-energy} and find the first integer radius $\ell$ for which
\begin{equation}
 E_{\mathrm{DQI}}^{\mathrm{ideal}}(m,\ell)<E_{\mathrm{cl}}.
 \label{eq:invert-ideal-dqi}
\end{equation}
This is the minimum radius at which even a perfect decoder could beat the classical point estimate.

\section{Low-weight codewords as a shared resource}
\label{sec:shared-resource}

Let $S=\{\mathbf{c}_1,\ldots,\mathbf{c}_L\}\subseteq C$ be a supplied collection of low-Hamming-weight codewords. Every $\mathbf{c}_j\in C$ is orthogonal to every codeword of $C^\perp$. Therefore each $\mathbf{c}_j$ is a parity check for the code that DQI must decode. The same $\mathbf{c}_j$ is also a useful cluster move for local-search-based optimization heuristics such as simulated annealing and greedy optimization. We make these two uses explicit below.

\subsection{Low-weight codewords as redundant parity checks}
\label{subsec:bit-flipping}

In a valid codeword, every parity check equation is satisfied. Any unsatisfied parity check equation shows that at least one of the code bits in its support has suffered a bit flip error. However, the violation of an individual parity check does not in general identify which bits have been flipped. Nonetheless, if the violated parity check equation has support on only a small number of bits then we can make a nonnegligible increase to our estimate of likelihood of error on each of these bits. Indeed, this is the basic principle behind decoders, such as belief propagation, for low density parity check (LDPC) codes, in which each parity check has support on only a few bits. Thus, when the dual code has many low Hamming weight codewords, we can use them as a large set of parity check equations. This BH decoder \cite{BossertHergert1986,BossertSchulzBitzer2022} is based on this principle. In this subsection we establish the foundations for both the standard serial BH decoder and our rollout-guided beam BH decoder.

For an error vector $\mathbf{y}\in\mathbb{F}_2^m$, define the syndrome vector $\mathbf{s}(\mathbf{y})\in\mathbb{F}_2^L$ componentwise by
\begin{equation}
 s_j(\mathbf{y})=\mathbf{c}_j\cdot \mathbf{y}
 \qquad (j=1,\ldots,L).
 \label{eq:selected-syndrome}
\end{equation}
A check is called \emph{unsatisfied} when $s_j(\mathbf{y})=1$. For coordinate $i$, let
\begin{equation}
 d_i=\sum_{j=1}^L(\mathbf{c}_j)_i
 \qquad\text{and}\qquad
 u_i(\mathbf{y})=\sum_{j=1}^L(\mathbf{c}_j)_i s_j(\mathbf{y}).
 \label{eq:degree-unsatisfied}
\end{equation}
Thus $d_i$ is the number of selected checks containing coordinate $i$, while $u_i(\mathbf{y})$ is the number of those checks that are unsatisfied.

Among the $d_i$ selected checks containing coordinate $i$, exactly $u_i(\mathbf{y})$ are unsatisfied and $d_i-u_i(\mathbf{y})$ are satisfied. Flipping $i$ makes the former satisfied and the latter unsatisfied. The net change $\Delta_i$ in the number of unsatisfied checks is therefore
\begin{equation}
 \Delta_i = d_i-2u_i(\mathbf{y}).
 \label{eq:score}
\end{equation}

In this paper we consider only codes and check pools in which each bit is contained in an equal number of parity checks of each weight. In the standard serial BH bit-flipping decoder, potential bit flips are evaluated directly according to $\Delta_i$ \cite{BossertHergert1986}. For each selected check $\mathbf{c}_j$, fix a witness $\mathbf{z}_j\in\mathbb{F}_2^n$ satisfying $B\mathbf{z}_j=\mathbf{c}_j$. Given the full syndrome $\boldsymbol{\sigma}=B^T\mathbf{y}$ and a round budget $T$, the serial BH algorithm proceeds as follows:
\begin{enumerate}
 \item Initialize the estimated error $\widehat{\mathbf{y}}=\mathbf{0}$ and the residual full syndrome $\boldsymbol{\tau}=\boldsymbol{\sigma}$.
 \item For $t=0,\ldots,T-1$:
 \begin{enumerate}
  \item If $\boldsymbol{\tau}=\mathbf{0}$, return $\widehat{\mathbf{y}}$.
  \item Compute the residual selected-check syndrome $s_j=\mathbf{z}_j\cdot\boldsymbol{\tau}$, then set $u_i=\sum_{j=1}^L(\mathbf{c}_j)_i s_j$ and $\Delta_i=d_i-2u_i$ for every coordinate $i$.
  \item Let $i$ be the smallest-index coordinate minimizing $\Delta_i$. Flip this coordinate even if the minimum score is nonnegative.
  \item Update $\widehat{\mathbf{y}}\leftarrow\widehat{\mathbf{y}}+\mathbf{e}_i$ and $\boldsymbol{\tau}\leftarrow\boldsymbol{\tau}+B^T\mathbf{e}_i$, where $\mathbf{e}_i$ is the $i$th unit vector.
 \end{enumerate}
 \item If the budget is exhausted, return $\widehat{\mathbf{y}}$.
\end{enumerate}

We modify serial BH decoding by weighting checks of different
Hamming weights and retaining several candidate flip sequences.  These
modifications use the supplied checks and the full syndrome and apply to any
binary linear code with such a check pool.

Partition $S$ into coordinate-regular subsets $S_1,\ldots,S_K$ of weights
$\omega_1,\ldots,\omega_K$.  Coordinate-regular means that the number $d_{b,i}$ of checks in $S_b$ containing coordinate $i$ is independent of $i$.
Write $d_{b,i}=d_b$ and define
\begin{equation}
 u_{b,i}(\mathbf y)=\sum_{\mathbf c_j\in S_b}(\mathbf c_j)_i s_j(\mathbf y).
 \label{eq:block-unsatisfied}
\end{equation}
For fixed positive multipliers $\mu_b$, the weighted number of unsatisfied
checks and its change on flipping coordinate $i$ are
\begin{align}
 U(\mathbf y)&=\sum_{b=1}^{K}\mu_b\sum_{\mathbf c_j\in S_b}s_j(\mathbf y),
 \label{eq:weighted-syndrome-weight}\\
 \Delta_i(\mathbf y)&=\sum_{b=1}^{K}\mu_b\bigl(d_b-2u_{b,i}(\mathbf y)\bigr).
 \label{eq:weighted-score}
\end{align}
At an estimate $\widehat{\mathbf y}$, these quantities are evaluated on the
residual error $\mathbf y+\widehat{\mathbf y}$ using
$s_j=\mathbf z_j\cdot\boldsymbol\tau$, where
$\boldsymbol\tau=\boldsymbol\sigma+B^T\widehat{\mathbf y}$.  Thus their
evaluation requires no knowledge of $\mathbf y$.  An independent-error
approximation suggests giving shorter checks greater weight; the derivation
and the fixed multipliers used here are given in
Appendix~\ref{app:beam-decoder}.

The search maintains a bounded list, or \emph{beam}, of partial error
estimates.  From each estimate it considers several coordinates with small
$\Delta_i$.  Each resulting candidate is evaluated by a short greedy
continuation, called a \emph{rollout}, and only a fixed number of candidates
are retained.  The continuation score favors both a
small weighted check syndrome and a steep recent decrease.  A bounded number
of rollouts branch over their first two choices, and promising intermediate
estimates can receive a further greedy continuation.  This permits an early
flip to be assessed by its subsequent effect on the check scores.

The implementation first tries a smaller search, then the full beam search,
and finally serial BH decoding if neither search has found an
estimate satisfying the full syndrome.  All search widths, depths, rollout
lengths, and continuation budgets are fixed before evaluation.  Their values,
the precise rollout score, and the stopping rules are specified in
Appendix~\ref{app:beam-decoder}. The decoder runs in time polynomial in
the blocklength $m$ and supplied pool size $L$.  The reported recovery
probabilities measure exact equality between the returned estimate and
$\mathbf y$, including when several estimates share the same syndrome.

\subsection{Low-weight codewords as classical cluster moves}
\label{subsec:cluster-moves}

For optimization algorithms based on local search, such as simulated annealing and greedy methods, the roughness of the optimization landscape is a key determinant of performance. As an extreme example, consider the case where $B$ is the identity matrix. Then, the objective function becomes $|\mathbf{x}-\mathbf{v}|$, a perfectly smooth Hamming ``cone'' centered at $\mathbf{v}$. In this case, it is clear that the following greedy bit flipping algorithm will find the global optimum in time $O(n)$ simply by querying the objective as a black box. Start with a random initial assignment for $\mathbf{x} \in \mathbb{F}_2^n$. Then try flipping each of the $n$ bits and accept the move if and only if the objective value is decreased.

At the opposite extreme, suppose that $B$ is chosen uniformly from $\mathbb{F}_2^{m\times n}$. Flipping assignment coordinate $j$ adds the $j$th column of $B$ to the residual. This column has expected Hamming weight $m/2$, so a nominally local move in assignment space changes an extensive fraction of the constraints. The single-variable neighborhood therefore has much less of the local correlation present in the identity-matrix example. This motivates searching for alternative moves that are local in residual space even when they are nonlocal in assignment space.

By varying $B$ from sparse to dense we can interpolate between the two examples above. Much research in max-XORSAT concentrates on the case that $B$ is relatively sparse. When each column is sparse, $C$ is a low density generator matrix code. The columns of $B$ are themselves low Hamming weight codewords in $C$. By flipping one bit of $\mathbf{x}$, one adds one such low Hamming weight codeword to the residual $B \mathbf{x} - \mathbf{v}$. Thus the objective is then changed by at most the Hamming weight of this codeword given by a column of $B$. For such $B$ this Hamming weight is relatively low and hence the objective function is relatively ``smooth.'' This makes it amenable to optimization by simulated annealing, which has the capacity to find its way across barriers separating local minima, provided these barriers are sufficiently small.

The notion of a rough optimization landscape is relative to a choice of moves on the landscape. Even if $B$ is a dense matrix, as in the second example above, we could in principle know low Hamming weight codewords of $C$ and thereby make moves on the search space guaranteed to incur limited change to the objective value. By definition, any such codeword $\mathbf{c}$ has a preimage $\mathbf{z}$ such that
\begin{equation}
  \label{eq:move-witness}
  B \mathbf{z} = \mathbf{c}.
\end{equation}
This preimage $\mathbf{z}$ will not in general have low Hamming weight even when $\mathbf{c}$ does. One can think of the nonzero entries in $\mathbf{z}$ as a ``cluster'' of bits that we flip together in order to make long-Hamming-distance moves on the search space that are guaranteed to incur at most a small objective-value change. Thus, although the objective is rough relative to single-bit flip moves, it is smooth relative to these cluster moves. Such cluster moves can substantially change the local-search geometry. In the example studied below, they are sufficiently effective that strict greedy descent already outperforms tuned single-variable simulated annealing; a cluster-move annealer improves the result further.

Throughout the rest of this paper we will frequently use the fact that a codeword of Hamming weight $w$ is a cluster move that changes the objective by at most $w$. For future reference, we formally elaborate on this using the following proposition, whose proof is straightforward.

\begin{proposition}[Exact cluster-move objective change]
\label{prop:cluster-energy}
Let
\begin{equation}
 \mathbf{r}=B\mathbf{x}-\mathbf{v}
 \label{eq:residual-definition}
\end{equation}
be the current residual. For any $\mathbf{c}\in C$ and any witness $\mathbf{z}_{\mathbf{c}}$ satisfying \eqref{eq:move-witness}, the move $\mathbf{x}\mapsto \mathbf{x}+\mathbf{z}_{\mathbf{c}}$ changes the residual and objective value according to
\begin{align}
 \mathbf{r}&\longmapsto \mathbf{r}+\mathbf{c},
 \label{eq:residual-cluster-move}\\
 |B(\mathbf{x}+\mathbf{z}_{\mathbf{c}})-\mathbf{v}|-|B\mathbf{x}-\mathbf{v}|
 &=|\mathbf{c}|-2\left|\operatorname{supp}(\mathbf{r})\cap\operatorname{supp}(\mathbf{c})\right|.
 \label{eq:cluster-energy-change}
\end{align}
\end{proposition}

Proposition~\ref{prop:cluster-energy} immediately yields a deterministic local optimizer. At each iteration, evaluate \eqref{eq:cluster-energy-change} for every $\mathbf{c}\in S$, choose a codeword giving the most negative change, apply it, and repeat. The procedure stops when no supplied codeword gives a strict improvement. We refer to this procedure as a \emph{low-weight-codeword greedy quench}.

For the syndrome-only hard-decision decoders studied here, each selected check directly reveals only the parity $\mathbf{c}_j\cdot\mathbf{y}$; because the error $\mathbf{y}$ is unknown, its exact overlap magnitude with $\mathbf{c}_j$ is not available. The classical optimizer, by contrast, knows its current residual $\mathbf{r}$ and can evaluate the full overlap magnitude in \eqref{eq:cluster-energy-change}. This distinction is one reason the same collection of codewords can be more informative to the classical optimizer than to a syndrome decoder.

\section{BCH examples and computational methods}
\label{sec:methods}

\subsection{Codes and low-weight-codeword resources}
\label{subsec:bch-resource}

We study three binary primitive narrow-sense BCH decoding codes: two of length $255$ and one of length $511$. A BCH code is a cyclic linear code specified by requiring its codeword polynomials to vanish at a prescribed sequence of powers of a primitive finite-field element; see \cite{MacWilliamsSloane1977} for a standard introduction. In the notation of Section~\ref{subsec:codes}, the decoded codes and corresponding optimization-code dimensions are
\begin{align}
 C_{91}^\perp&=[255,91,\geq51],
 &\dim C_{91}&=164,
 \label{eq:bch-91-code}\\
 C_{163}^\perp&=[255,163,\geq25],
 &\dim C_{163}&=92,
 \label{eq:bch-163-code}\\
 C_{184}^\perp&=[511,184,\geq91],
 &\dim C_{184}&=327.
 \label{eq:bch-184-code}
\end{align}
The subscripts label the decoded-code dimensions; within any configuration we continue to use the generic notation $C=\operatorname{im}B$ and $C^\perp=\ker B^T$.

For greedy optimization and simulated annealing with single-bit flips, the columns of $B$ are a fixed systematic basis of $C$. We construct this basis by reducing the cyclic generator matrix of $C^\perp$ to reduced row-echelon form, using increasing coordinate order for the pivots, and assigning one nullspace basis vector to each free coordinate. Numbering matrix rows from $1$ to $m$, the free coordinates are
\begin{equation}
 I_0=\{m-n+1,\ldots,m\},\qquad B_{I_0}=I_n,
 \label{eq:systematic-information-set}
\end{equation}
where $B_{I_0}$ denotes the rows indexed by $I_0$ and $I_n$ is the $n\times n$ identity matrix. We use this basis without random scrambling. Its column weights range from $36$ to $58$, $74$ to $96$, and $74$ to $114$ for the three codes, respectively.

An invertible change of assignment variables preserves $C$ and all achievable residuals, but changes the columns of $B$ and hence the moves available to single-bit local search. Our bit-flip results refer to the systematic basis just specified. Cluster moves are specified directly as codewords in $C$ and retain their residual-space action under such a change of basis. The Prange baseline below also depends only on $C$ and its chosen information sets.

To obtain a list of low-weight codewords, we used deterministic sharded implementations of Stern's low-weight-codeword search \cite{Stern1989}. We followed this by expansion under cyclic shifts and the Frobenius automorphism, that is, a coordinate permutation induced by squaring the nonzero elements of the binary extension field used to define the BCH code.
With this procedure, we obtained the certified length-$255$ pools
\begin{align}
 S_{20}&\subset C_{91}, & |S_{20}|&=120{,}360,
 \label{eq:p91-pool}\\
 S_{48}&\subset C_{163}, & |S_{48}|&=145{,}860,
 \label{eq:p163-pool}
\end{align}
whose codewords have weights $20$ and $48$, respectively. 

For the length-$511$ code, we partitioned the study into a resource-selection stage and an independent confirmation stage. In the first stage, we constructed a finite candidate pool from $27$ representative codewords of $C_{184}$. Indexing the coordinates by $j\in\mathbb Z_{511}$, for each representative we included every distinct image under the coordinate permutations
\begin{equation}
 j\longmapsto 2^a j+b \pmod{511},
 \label{eq:b51-affine-action}
\end{equation}
where $a\in\{0,\ldots,8\}$ and $b\in\mathbb Z_{511}$. Thus each representative generated a complete orbit under cyclic shifts and the Frobenius automorphism. The resulting capped pool contained $124{,}173$ codewords in $27$ orbits. We then compared several fixed subsets of this pool to determine how the choice of redundant checks affected decoder performance.

Let $S_{\mathrm{full}}$ denote the union of all $27$ retained orbits. The exploratory comparison identified two configurations for further study. The first,
\begin{equation}
 S_{32}=\{\mathbf{c}\in S_{\mathrm{full}}:|\mathbf{c}|=32\},
 \label{eq:b51-w32-resource}
\end{equation}
is the union of three weight-$32$ orbits and contains $13{,}797$ codewords. The second is $S_{\mathrm{full}}$ itself, which contains $124{,}173$ codewords: $13{,}797$ of weight $32$, $59{,}787$ of weight $58$, and $50{,}589$ of weight $60$. We froze these resources, together with their associated decoder and optimization parameters, before beginning the second stage.

In the second stage, with the matrix $B$ and both resources fixed, we used fresh random error samples to test the decoders and fresh uniformly random right-hand-side vectors $\mathbf{v}\in\mathbb{F}_2^{511}$ to define the max-XORSAT instances. The decoder samples are organized into the nested Hamming paths described in Subsection~\ref{subsec:dqi-estimation-methods}. None of these data had been used for resource selection or parameter tuning. The independent confirmation data provide the length-$511$ results reported in Table~\ref{tab:method-comparison}. Every retained codeword in all four resources was checked for membership in the relevant optimization code and for exact Hamming weight. Thus, the term ``full'' refers to the entire finite pool retained in the first stage rather than to the set of all codewords of the indicated weights in $C_{184}$. We do not claim that any of the four resources contains all codewords of its stated weights.

The four resources have span dimensions
\begin{align}
 \dim\operatorname{span}_{\mathbb F_2}S_{20}&=164=\dim C_{91},
 \label{eq:p91-pool-span}\\
 \dim\operatorname{span}_{\mathbb F_2}S_{48}&=84<92=\dim C_{163},
 \label{eq:p163-pool-span}\\
 \dim\operatorname{span}_{\mathbb F_2}S_{32}&=255<327=\dim C_{184},
 \label{eq:b51-w32-span}\\
 \dim\operatorname{span}_{\mathbb F_2}S_{\mathrm{full}}&=327=\dim C_{184}.
 \label{eq:b51-full-span}
\end{align}
Thus the selected checks determine the full decoding syndrome for the $[255,91]$ configuration and the $[511,184]$ full-resource configuration, whereas they span a proper subspace for the $[255,163]$ configuration and the $[511,184]$ weight-$32$ configuration. In every case, however, stopping is tested using the full syndrome, so a vanishing selected-check syndrome by itself is never declared a decoding success.

All four selected resources are coordinate-regular. Every coordinate belongs to $9{,}440$ codewords of $S_{20}$, $27{,}456$ codewords of $S_{48}$, $864$ codewords of $S_{32}$, and $13{,}590$ codewords of $S_{\mathrm{full}}$.

\subsection{Decoder experiments}
\label{subsec:decoder-experiment}

We evaluate the beam decoder and the serial BH baseline on all four configurations. Both receive the full syndrome $B^T\mathbf{y}$ and the supplied codeword pool $S$, without access to $\mathbf{y}$ or its weight. Beam is evaluated through weights $36$, $16$, $38$, and $38$, respectively. Serial BH is evaluated through $36$, $16$, $72$, and $72$, with round budgets of $64$, $32$, $128$, and $128$ and unweighted check scores. Each reported polynomial is supported within the corresponding evaluated range.

All checks have the same multiplier on each of the three single-weight pools. On the mixed length-$511$ pool, beam uses multipliers $(256,6,4)$ for checks of weights $(32,58,60)$. These favor the shorter checks, whose parity gives a stronger signal about an individual error bit. Appendix~\ref{app:beam-decoder} gives the complete search settings and stopping rules. The comparison on this pool measures the combined change in search and weighting.

Exact recovery is assessed against the sampled error outside the decoder. An incorrect estimate with the correct full syndrome is counted as a miscorrection. Satisfying only the selected redundant checks is insufficient for acceptance, and we require that the full residual syndrome  vanishes. All decoder settings and coefficient-selection rules were fixed before their evaluation samples were examined. The length-$511$ beam data contain successful decodings at the last tested shell of weight $38$, yet they provide no measurement of beam performance above that weight.

\subsection{Selecting and evaluating the decoder-adapted DQI polynomial}
\label{subsec:dqi-estimation-methods}

Theorem~\ref{thm:decoder-aware-dqi} gives a direct plug-in procedure for adapting the DQI polynomial to a decoder. On a coefficient-selection sample, we estimate the shellwise success probabilities $q_0,\ldots,q_\ell$ and the adjacent-shell joint-success probabilities $p_0,\ldots,p_{\ell-1}$, substitute them into the tridiagonal matrices $Q_D^{(m,\ell)}$ and $A_D^{(m,\ell)}$, and solve the generalized eigenvalue problem in \eqref{eq:generalized-eigenproblem}. We then freeze the resulting coefficient vector and estimate its performance on a disjoint evaluation sample. Thus the reported value is the performance of a fixed, explicitly constructed polynomial rather than the result of selecting and evaluating a polynomial on the same statistical fluctuations.

We obtain all of the required probabilities efficiently from nested Hamming paths. For path $j$, sample a uniformly random permutation $\pi_j$ of the $m$ coordinates and define
\begin{equation}
 \mathbf{y}_{j,k}=\sum_{r=1}^{k}\mathbf{e}_{\pi_j(r)},
 \qquad k=0,\ldots,\ell.
 \label{eq:nested-hamming-path}
\end{equation}
The prefix $\mathbf{y}_{j,k}$ is uniform on shell $k$, while $(\mathbf{y}_{j,k},\mathbf{y}_{j,k+1})$ is uniform among directed edges from shell $k$ to shell $k+1$. With
\begin{equation}
 I_{j,k}=\mathbf{1}\!\left[\operatorname{Dec}(B^T\mathbf{y}_{j,k})=\mathbf{y}_{j,k}\right],
 \label{eq:path-correctness-indicator}
\end{equation}
$N$ paths give the unbiased estimates
\begin{align}
 \widehat q_k&=\frac{1}{N}\sum_{j=1}^{N}I_{j,k},
 \label{eq:q-estimator}\\
 \widehat p_k&=\frac{1}{N}\sum_{j=1}^{N}I_{j,k}I_{j,k+1}.
 \label{eq:p-estimator}
\end{align}
This construction has a simple computational advantage over sampling every probability separately. Obtaining $N$ independent observations for each $q_k$ would require $N(\ell+1)$ decoder calls, while obtaining $N$ independent observations for each $p_k$ would require another $2N\ell$ calls because both endpoints of every sampled edge must be decoded. The nested paths provide the same number of observations for every $q_k$ and $p_k$ using only $N(\ell+1)$ decoder calls, a reduction by a factor approaching three.

From the coefficient-selection paths we form
\begin{align}
 (\widehat Q_{\mathrm{sel}})_{k,k}&=\widehat q_k,
 \label{eq:selection-Q}\\
 (\widehat A_{\mathrm{sel}})_{k,k+1}
 &=(\widehat A_{\mathrm{sel}})_{k+1,k}
 =\widehat p_k\sqrt{(k+1)(m-k)}.
 \label{eq:selection-A}
\end{align}
The decoder-adapted vector $\widehat{\mathbf w}_{\mathrm{adapt}}$ is the leading generalized eigenvector of $(\widehat A_{\mathrm{sel}},\widehat Q_{\mathrm{sel}})$ on the support of $\widehat Q_{\mathrm{sel}}$. We normalize it by $\sum_{k=0}^{\ell}\widehat w_k^2=1$ and fix its overall sign by requiring $\widehat w_0\geq0$. For the length-$255$ comparison in Section~\ref{subsec:decoder-aware-results}, we also evaluate the polynomial optimized for a perfect decoder through the same cutoff; this vector is likewise fixed before the evaluation data are examined.

After freezing $\widehat{\mathbf w}_{\mathrm{adapt}}$, we repeat the same probability estimates on the independent evaluation paths and form $\widehat Q_{\mathrm{eval}}$ and $\widehat A_{\mathrm{eval}}$. The final plug-in estimates are
\begin{align}
 \widehat E_{\mathrm{DQI}}
 &=\frac{1}{2}\left(
 m-\frac{\widehat{\mathbf w}_{\mathrm{adapt}}^T
 \widehat A_{\mathrm{eval}}\widehat{\mathbf w}_{\mathrm{adapt}}}
 {\widehat{\mathbf w}_{\mathrm{adapt}}^T
 \widehat Q_{\mathrm{eval}}\widehat{\mathbf w}_{\mathrm{adapt}}}
 \right),
 \label{eq:evaluation-plugin-residual}\\
 \widehat\pi_{\mathrm{post}}
 &=\widehat{\mathbf w}_{\mathrm{adapt}}^T
 \widehat Q_{\mathrm{eval}}\widehat{\mathbf w}_{\mathrm{adapt}}.
 \label{eq:evaluation-plugin-postselection}
\end{align}
The estimates $\widehat q_k$ and $\widehat p_k$ obtained from the same paths can be correlated, because the same sequence of decoder outcomes contributes to every shell and adjacent-shell boundary. Assigning separate error bars to all of these probabilities and then propagating their full covariance through the ratio in \eqref{eq:evaluation-plugin-residual} would be cumbersome. Instead, we resample complete blocks of evaluation paths and repeat the entire plug-in calculation. The resulting task-block bootstrap directly gives confidence intervals for the final BH-DQI residuals reported in Table~\ref{tab:dqi-evaluation}, while retaining all within-path correlations. As a separate check on coefficient selection, we resample the coefficient-selection blocks, refit the generalized eigenvector, and evaluate each refitted vector on the unchanged evaluation sample. Appendix~\ref{subsec:black-box-estimation} justifies the nested-path estimates, describes these two resampling calculations, and records the sample sizes.

\subsection{Prange's information-set baseline}
\label{subsec:prange}

We apply Prange's information-set method \cite{Prange1962} directly to the optimization code $C$. In max-XORSAT language, this is the truncation heuristic described in \cite[extended version, Section~11.3]{JordanEtAl2025DQI}. An information set is a set $I$ of $n$ row indices for which $B_I$ is invertible. Satisfying those constraints gives the candidate assignment and residual
\begin{equation}
 \mathbf{x}^{(I)}=B_I^{-1}\mathbf{v}_I,
 \qquad
 \mathbf{r}^{(I)}=B\mathbf{x}^{(I)}+\mathbf{v}.
 \label{eq:prange-candidate}
\end{equation}
We evaluate $N_{\mathrm{IS}}$ information sets and return the candidate of least Hamming residual, breaking ties in favor of the first candidate. This procedure uses only $B$ and $\mathbf{v}$. It is a direct classical optimizer, whereas the BH decoders used by DQI decode $C^\perp$.

For any fixed information set independent of a uniformly random $\mathbf{v}$, the residual vanishes on $I$. Conditional on $\mathbf{v}_I$, the remaining target bits are independent and uniform, so for every full-column-rank $B$ it holds that 
\begin{equation}
 |\mathbf{r}^{(I)}|\sim\operatorname{Binomial}(m-n,1/2),
 \qquad
 \mathbb E|\mathbf{r}^{(I)}|=\frac{m-n}{2}.
 \label{eq:prange-single-trial}
\end{equation}
As candidates from different information sets on the same target are correlated, we evaluate the improvement from repeated trials empirically.

Our main budget is $N_{\mathrm{IS}}=m$, with intermediate results recorded after $1$, $16$, and $64$ trials. The first information set is $I_0$ in \cref{eq:systematic-information-set}. For the remaining trials, we first form a full-rank parity-check matrix of $C$ by generic Gaussian elimination on $B$. Each independently generated coordinate permutation gives an order in which to scan its columns. We retain a column whenever it increases the span, stopping after $m-n$ columns; the complementary coordinates form the information set $I$. This specifies a distribution over valid information sets without requiring repeated rejection of singular submatrices. The resulting sets need not be uniform over all information sets. All sets are chosen independently of the target vectors and are reused across the $2{,}048$ targets. One bank of sets is fixed for the main comparison, and two additional independently seeded banks measure sensitivity to this choice; they are evaluated separately.

The number of trials is fixed before evaluation. Gaussian elimination takes polynomial work per trial, and the budget $N_{\mathrm{IS}}=m$ therefore gives a polynomial-time optimizer without a target-dependent stopping condition. We separate preparation of the information sets and their linear maps from their application to individual targets when reporting computational cost.

\subsection{Greedy Optimization and Simulated Annealing}
\label{subsec:classical-experiment}

We compare two local-search algorithms, greedy optimization and simulated annealing, each using either single-bit flips or cluster moves drawn from the low-weight-codeword resources described in Subsection~\ref{subsec:bch-resource}. Greedy optimization starts at $\mathbf{x}=\mathbf{0}$ and repeatedly applies the available move that gives the largest strict decrease in the objective, terminating when no available move improves it.

Each simulated-annealing restart begins from a uniformly random assignment, performs complete sweeps, and retains the best state encountered. Starting at $1/T_0$, we increment the inverse temperature by $(1/T_f-1/T_0)/N_{\mathrm{sweep}}$ before each sweep. After all restarts, we apply a single greedy quench to the best state found, using the same move set. A sweep proposes every move in the chosen move set once. Thus, if $N_{\mathrm{move}}$ is the number of available moves, $N_{\mathrm{sweep}}$ is the number of sweeps per restart, and $N_{\mathrm{restart}}$ is the number of restarts, then the annealing phase makes $N_{\mathrm{move}}N_{\mathrm{sweep}}N_{\mathrm{restart}}$ Metropolis proposals before the final quench. For bit-flip annealing, $N_{\mathrm{move}}=n=\dim C$, the number of assignment variables, which is $164$, $92$, or $327$ for the configurations studied here. For cluster annealing, the move set consists of the supplied low-weight codewords, so $N_{\mathrm{move}}=|S|$. Table~\ref{tab:sa-tuning} gives the exact counts; all eight annealing phases use between $1.9$ and $2.1$ million proposals per instance. These counts exclude the final data-dependent greedy quench and match attempted moves rather than wall-clock cost, since a cluster proposal and a bit-flip proposal need not have the same implementation cost.

All annealing parameters were fixed before the final evaluation. The schedules retuned for the matched-proposal comparison were selected on disjoint tuning instances. Each retuned schedule was a coordinatewise empirical minimum on its tested grid. With the other parameters fixed, the nearest tested value on each available side had no lower empirical mean residual. Schedules already within the target proposal range were carried forward unchanged.

Within each configuration, all four algorithm/move-set combinations were evaluated on the same $2{,}048$ held-out offsets $\mathbf{v}$, the right-hand-side vectors defining the max-XORSAT instances. Cluster-move simulated annealing outperformed bit-flip simulated annealing on every held-out offset in all four configurations.

\begin{table}[htbp]
 \centering
 \caption{Frozen simulated-annealing protocols used in the matched-proposal final comparisons. Every annealing phase uses between $1.9$ and $2.1$ million Metropolis proposals per instance; counts exclude the final greedy quench. The repeated length-$511$ bit-flip protocol is common to both resource configurations.}
 \label{tab:sa-tuning}
 \scriptsize
 \resizebox{\linewidth}{!}{%
 \begin{tabular}{llrrrrrr}
  \toprule
  Configuration & Move set & Moves/sweep & Sweeps/restart & Restarts & $T_0$ & $T_f$ & Proposals \\
  \midrule
  $C^\perp=[255,91,\geq51]$ & Bit flips & $164$ & $2{,}936$ & $4$ & $1$ & $0.875$ & $1{,}926{,}016$ \\
   & Cluster moves & $120{,}360$ & $16$ & $1$ & $0.375$ & $0.25$ & $1{,}925{,}760$ \\
  \addlinespace[2pt]
  $C^\perp=[255,163,\geq25]$ & Bit flips & $92$ & $1{,}360$ & $16$ & $1.5$ & $1.375$ & $2{,}001{,}920$ \\
   & Cluster moves & $145{,}860$ & $7$ & $2$ & $0.5$ & $0.5$ & $2{,}042{,}040$ \\
  \addlinespace[2pt]
  $C^\perp=[511,184,\geq91]$ (weight-32 checks) & Bit flips & $327$ & $1{,}603$ & $4$ & $1.5$ & $1.5$ & $2{,}096{,}724$ \\
   & Cluster moves & $13{,}797$ & $152$ & $1$ & $0.75$ & $0.5$ & $2{,}097{,}144$ \\
  \addlinespace[2pt]
  $C^\perp=[511,184,\geq91]$ (full capped checks) & Bit flips & $327$ & $1{,}603$ & $4$ & $1.5$ & $1.5$ & $2{,}096{,}724$ \\
   & Cluster moves & $124{,}173$ & $16$ & $1$ & $0.5$ & $0.5$ & $1{,}986{,}768$ \\
  \bottomrule
 \end{tabular}}
\end{table}

\section{Results}
\label{sec:results}

\subsection{Prange and the classical comparisons}
\label{subsec:prange-results}

Table~\ref{tab:prange-comparison} shows Prange's measured residuals as the information-set budget increases. The single-trial values agree with the exact means in \cref{eq:prange-single-trial}. At $N_{\mathrm{IS}}=m$, the residuals are $32.196$, $63.557$, and $71.479$ for the three codes. These are below the beam-DQI residuals in every configuration. Prange also outperforms both cluster methods at length $511$ and has a lower residual than either cluster-annealing configuration on each of the $2{,}048$ targets. At length $255$, cluster annealing retains an advantage: its mean residuals are $30.172$ and $58.726$, compared with $32.196$ and $63.557$ for Prange.

\begin{table}[htbp]
 \centering
 \caption{Prange mean residuals on the same $2{,}048$ uniformly random targets per code used for the classical comparisons. The first column of numbers is the exact single-trial expectation; the remaining columns are measured means for one fixed bank of information sets. Brackets give $95\%$ target-bootstrap intervals conditional on that bank. The length-$511$ result applies to both pool configurations because Prange does not use the pools. Lower values are better.}
 \label{tab:prange-comparison}
 \footnotesize
 \setlength{\tabcolsep}{4pt}
 \resizebox{\linewidth}{!}{%
 \begin{tabular}{lccccc}
  \toprule
  Decoding code & Exact $N_{\mathrm{IS}}=1$ & $N_{\mathrm{IS}}=1$ & $16$ & $64$ & $N_{\mathrm{IS}}=m$ [95\% CI] \\
  \midrule
  $C^\perp=[255,91,\geq51]$ & $45.5$ & $45.644$ & $37.138$ & $34.498$ & $32.196\ [32.114,32.278]$ \\
  $C^\perp=[255,163,\geq25]$ & $81.5$ & $81.450$ & $70.219$ & $66.663$ & $63.557\ [63.446,63.667]$ \\
  $C^\perp=[511,184,\geq91]$ & $92.0$ & $92.008$ & $80.007$ & $76.181$ & $71.479\ [71.367,71.592]$ \\
  \bottomrule
 \end{tabular}}
\end{table}

The comparison uses all $2{,}048$ previously held-out targets for each code, with the information-set budgets and bank seeds fixed before the new outcomes were examined. We resample targets jointly for paired comparisons with the retained classical results. Across the three fixed information-set banks, the mean residuals range over $32.161$--$32.196$, $63.537$--$63.557$, and $71.448$--$71.479$, respectively. No bank is selected on the basis of these outcomes.

Table~\ref{tab:prange-timing} reports local costs on one thread of an Apple M5 processor. The timings use $32$ evenly spaced target indices fixed before measurement and the existing annealing schedules. Prange's linear maps can be prepared once for a fixed code and reused. We therefore report both the per-target residual-search time with shared preparation and the total time for an isolated solve that repeats preparation. The annealing times include the final greedy quench. These measurements compare implementation costs at the stated budgets; they do not equate an information-set trial with an annealing proposal.

\begin{table}[htbp]
 \centering
 \caption{Local computational cost in milliseconds at the reported budgets. Prange preparation is shared across targets; residual search is the batch application time divided by $32$, excluding assignment reconstruction and output. The isolated-solve column is the median total time including preparation, assignment reconstruction, and output. Annealing columns give median annealing-plus-quench time, excluding model loading and output. All methods use one thread on the same machine; these columns expose different cost components rather than define a matched-runtime experiment.}
 \label{tab:prange-timing}
 \footnotesize
 \setlength{\tabcolsep}{4pt}
 \resizebox{\linewidth}{!}{%
 \begin{tabular}{lccccc}
  \toprule
  Instance & \shortstack{Prange shared\\preparation} & \shortstack{Prange residual\\search / target} & \shortstack{Prange isolated\\solve} & \shortstack{Bit-flip\\SA} & \shortstack{Cluster\\SA} \\
  \midrule
  $C^\perp=[255,91,\geq51]$ & $8.327$ & $0.165$ & $10.984$ & $12.264$ & $15.656$ \\
  $C^\perp=[255,163,\geq25]$ & $18.917$ & $0.300$ & $21.857$ & $13.029$ & $20.967$ \\
  \shortstack[l]{$C^\perp=[511,184,\geq91]$\\(weight-32 checks)} & $59.868$ & $0.756$ & $70.322$ & $13.366$ & $14.368$ \\
  \shortstack[l]{$C^\perp=[511,184,\geq91]$\\(full capped checks)} & $59.868$ & $0.756$ & $70.322$ & $13.366$ & $16.158$ \\
  \bottomrule
 \end{tabular}}
\end{table}

\subsection{Decoder performance and DQI coefficient adaptation}
\label{subsec:decoder-aware-results}

Table~\ref{tab:dqi-evaluation} reports the beam and serial BH results with their postselection probabilities and sampling intervals. The beam intervals have half-width below $0.59$ constraints, and the serial BH intervals have half-width below $0.027$. These uncertainties are small relative to the differences from the classical methods in Table~\ref{tab:method-comparison}. The two decoders use separately selected polynomials; the comparison measures the DQI performance obtained with each complete decoder and polynomial choice. With only $32$ independent evaluation paths per beam configuration, the bootstrap intervals may miss rare decoding failures absent from the sample. The perfect-decoder bound is independent of these estimates.

\begin{table}[H]
 \centering
 \caption{Independent evaluation of the frozen decoder-adapted DQI polynomials for beam decoding and the serial BH baseline. Brackets give $95\%$ task-block bootstrap intervals for the mean residual. The residual means are the DQI entries in Table~\ref{tab:method-comparison}; postselection probabilities are point estimates.}
 \label{tab:dqi-evaluation}
 \scriptsize
 \resizebox{\linewidth}{!}{%
 \begin{tabular}{llcc}
  \toprule
  Configuration & Decoder & Mean residual with $95\%$ interval & Postselection \\
  \midrule
  $C^\perp=[255,91,\geq51]$ & Rollout-beam BH & $47.665\ [47.244,48.251]$ & $0.9905$ \\
   & Serial BH & $55.284\ [55.268,55.299]$ & $0.9777$ \\
  \addlinespace[2pt]
  $C^\perp=[255,163,\geq25]$ & Rollout-beam BH & $75.951\ [75.516,76.465]$ & $0.9762$ \\
   & Serial BH & $83.600\ [83.585,83.615]$ & $0.9534$ \\
  \addlinespace[2pt]
  $C^\perp=[511,184,\geq91]$ (weight-32 checks) & Rollout-beam BH & $139.881\ [139.510,140.295]$ & $0.9886$ \\
   & Serial BH & $151.919\ [151.892,151.946]$ & $0.9732$ \\
  \addlinespace[2pt]
  $C^\perp=[511,184,\geq91]$ (full capped checks) & Rollout-beam BH & $140.101\ [139.591,140.640]$ & $0.9783$ \\
   & Serial BH & $164.024\ [164.000,164.049]$ & $0.9716$ \\
  \bottomrule
 \end{tabular}}
\end{table}

\begin{figure}[htbp]
 \centering
 \includegraphics[width=0.96\linewidth]{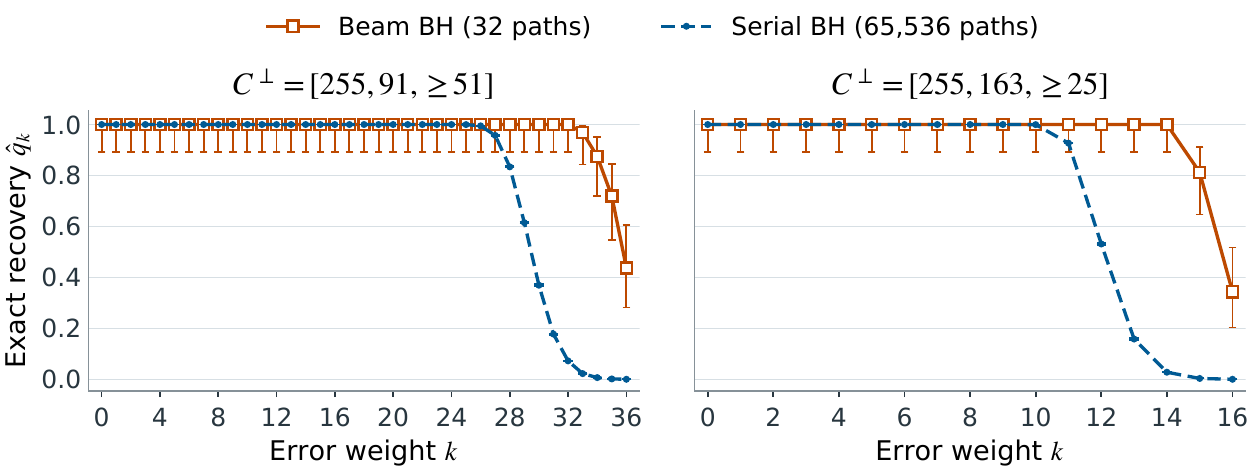}
 \caption{Exact recovery probability on each Hamming shell for beam (open squares) and serial BH (dots) on the length-$255$ codes. Error bars are pointwise $95\%$ Wilson intervals. Each beam curve uses $32$ independent evaluation paths, while each serial BH curve uses $65{,}536$. Success on every sampled error in a shell does not imply a guaranteed decoding radius.}
 \label{fig:decoder-success}
\end{figure}

Figure~\ref{fig:decoder-success} shows how beam changes the measured success probabilities on the two length-$255$ codes. Its higher success rates on the outer shells allow the DQI polynomial to use errors of larger weight.

To measure the benefit of adapting the polynomial, for the two length-$255$ configurations we also evaluate the polynomial optimized for a perfect decoder through the same cutoff. Table~\ref{tab:dqi-adaptation} compares the two fixed polynomial choices on the same independent evaluation paths for both decoders.

\begin{table}[H]
 \centering
 \caption{DQI performance for the two length-$255$ configurations with the beam decoder and serial BH baseline. Residual and postselection brackets are $95\%$ task-block bootstrap intervals from the independent evaluation paths.}
 \label{tab:dqi-adaptation}
 \scriptsize
 \resizebox{\linewidth}{!}{%
 \begin{tabular}{lllcc}
  \toprule
  Instance & Decoder & Polynomial & Mean residual & Postselection \\
  \midrule
  $C^\perp=[255,91,\geq51]$ & Rollout-beam BH & Decoder-adapted $P$ & $47.665\ [47.244,48.251]$ & $0.9905\ [0.9808,0.9969]$ \\
   &  & Perfect-decoder $P$ & $48.586\ [47.210,50.316]$ & $0.9416\ [0.9031,0.9716]$ \\
   & Serial BH & Decoder-adapted $P$ & $55.284\ [55.268,55.299]$ & $0.9777\ [0.9774,0.9780]$ \\
   &  & Perfect-decoder $P$ & $75.372\ [75.225,75.522]$ & $0.2070\ [0.2060,0.2080]$ \\
  \addlinespace[2pt]
  $C^\perp=[255,163,\geq25]$ & Rollout-beam BH & Decoder-adapted $P$ & $75.951\ [75.516,76.465]$ & $0.9762\ [0.9652,0.9864]$ \\
   &  & Perfect-decoder $P$ & $76.614\ [75.756,77.545]$ & $0.9315\ [0.9016,0.9596]$ \\
   & Serial BH & Decoder-adapted $P$ & $83.600\ [83.585,83.615]$ & $0.9534\ [0.9530,0.9538]$ \\
   &  & Perfect-decoder $P$ & $92.847\ [92.778,92.916]$ & $0.2738\ [0.2727,0.2749]$ \\
  \bottomrule
 \end{tabular}}
\end{table}

For serial BH decoding, adapting the polynomial reduces the mean residual by $20.089$ constraints for $C_{91}$ and $9.247$ constraints for $C_{163}$; the paired bootstrap intervals are $[19.946,20.234]$ and $[9.185,9.309]$, respectively, while the postselection probability increases by factors of approximately $4.72$ and $3.48$. For rollout-guided beam BH decoding, because the decoder succeeds on every sampled error through shell $32$ on $C_{91}$ ($43.8\%$ on shell $36$) and through shell $14$ on $C_{163}$ ($34.4\%$ on shell $16$), even the unadapted perfect-decoder polynomial achieves postselection probabilities above $0.93$, and adapting the polynomial further reduces the estimated mean residual from $48.586$ to $47.665$ on $C_{91}$ and from $76.614$ to $75.951$ on $C_{163}$.

\begin{figure}[htbp]
 \centering
 \includegraphics[width=0.96\linewidth]{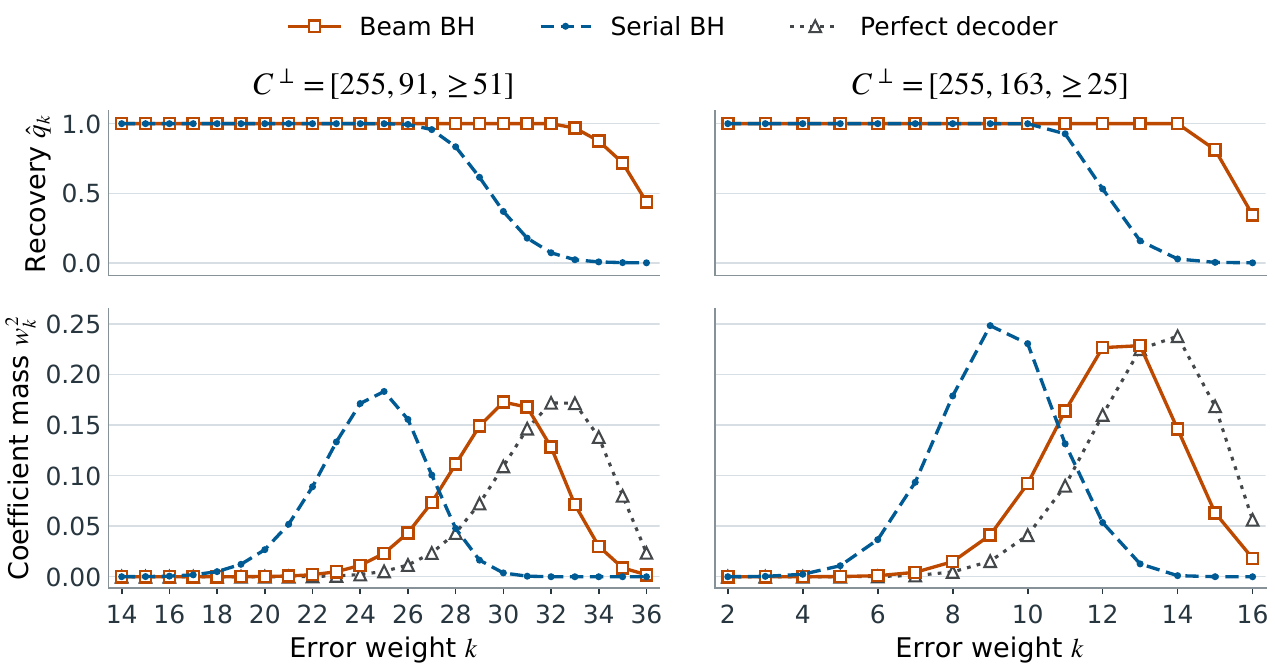}
 \caption{Coefficient mass $w_k^2$ for the length-$255$ decoder-adapted polynomials (serial BH and rollout-guided beam BH) and the perfect-decoder polynomial, together with the shellwise decoder success probabilities $q_k$ on independent evaluation data. The columns correspond to $[255,91]$ (left) and $[255,163]$ (right). The upper panels show $q_k$ and the lower panels show $w_k^2$. Beam decoding has higher success probabilities on the outer sampled shells, allowing the adapted polynomial to place more weight there.}
 \label{fig:dqi-coefficients}
\end{figure}

Figure~\ref{fig:dqi-coefficients} illustrates both effects. For serial BH on the $[255,91]$ code, $97.9\%$ of the adapted coefficient mass $w_k^2$ lies on shells $k\leq28$, compared with $8.7\%$ for the perfect-decoder polynomial; under rollout-guided beam BH, $72.9\%$ of the adapted mass shifts outward onto shells $29\le k\le 36$. Similarly, on the $[255,163]$ code, $80.1\%$ of the serial BH adapted mass lies on shells $k\leq10$ (versus $6.3\%$ for the perfect-decoder polynomial), whereas $84.6\%$ of the rollout-beam BH adapted mass lies on shells $11\le k\le 16$. In each case, the adapted polynomial concentrates weight on the shells where the corresponding decoder succeeds reliably.

A narrow evaluation interval quantifies sampling uncertainty in the estimated performance of the polynomial that was actually selected, while leaving open whether the coefficient-selection sample was sufficiently large. We therefore resampled the length-$255$ coefficient-selection paths in blocks, refit the polynomial $2{,}000$ times, and evaluated every refitted polynomial on the unchanged independent evaluation paths. Table~\ref{tab:dqi-selection-stability} reports the resulting spread in held-out performance. These ranges serve as stability diagnostics for the selection procedure rather than confidence intervals for the reported means.

\begin{table}[H]
 \centering
 \caption{Stability of held-out DQI performance under block-bootstrap refitting of the length-$255$ coefficient-selection data. The last column is the central $95\%$ range over $2{,}000$ refits, each scored on the same untouched evaluation sample.}
 \label{tab:dqi-selection-stability}
 \scriptsize
 \begin{tabular}{llcc}
  \toprule
  Configuration & Decoder & Full-sample fit & Central $95\%$ range after refitting \\
  \midrule
  $C^\perp=[255,91,\geq51]$ & Rollout-beam BH & $47.6652$ & $[47.5461,47.9605]$ \\
   & Serial BH & $55.2835$ & $[55.2834,55.2840]$ \\
  \addlinespace[2pt]
  $C^\perp=[255,163,\geq25]$ & Rollout-beam BH & $75.9513$ & $[75.9240,76.0896]$ \\
   & Serial BH & $83.6001$ & $[83.6001,83.6003]$ \\
  \bottomrule
 \end{tabular}
\end{table}

The endpoints of the central $95\%$ ranges after refitting lie within $0.001$ constraints of the full-sample fit for serial BH and within $0.30$ constraints for rollout-beam BH on both length-$255$ configurations. Within these ranges, the ordering among the methods is unchanged on the fixed evaluation sample.

\subsection{Comparison with the perfect-decoder bound}
\label{subsec:bound-results}

Proposition~\ref{prop:perfect-decoder-benchmark} bounds the best residual of any deterministic decoder at a fixed cutoff. Table~\ref{tab:perfect-decoder-comparison} evaluates the bound at the cutoffs actually tested for beam. Every bound is above both the corresponding cluster-greedy residual and the Prange residual. Thus even perfect decoding through these cutoffs would be insufficient to match the observed mean residual of either of these classical methods.

\begin{table}[H]
 \centering
 \caption{Beam-DQI residuals and the exact perfect-decoder bound at the tested beam cutoff, compared with classical cluster greedy search and Prange with $N_{\mathrm{IS}}=m$. Lower values are better. The bound applies to deterministic syndrome decoders and target-independent DQI polynomials supported through the stated cutoff, with the residual averaged over uniformly random targets.}
 \label{tab:perfect-decoder-comparison}
 \small
 \resizebox{\linewidth}{!}{%
 \begin{tabular}{lccccc}
  \toprule
  Instance & Beam cutoff & Beam DQI & Perfect-decoder bound & Cluster greedy & Prange \\
  \midrule
  $C^\perp=[255,91,\geq51]$ & $36$ & $47.665$ & $45.589$ & $35.203$ & $32.196$ \\
  $C^\perp=[255,163,\geq25]$ & $16$ & $75.951$ & $73.884$ & $62.067$ & $63.557$ \\
  \shortstack[l]{$C^\perp=[511,184,\geq91]$\\(weight-32 checks)} & $38$ & $139.881$ & $132.132$ & $115.115$ & $71.479$ \\
  \shortstack[l]{$C^\perp=[511,184,\geq91]$\\(full capped checks)} & $38$ & $140.101$ & $132.132$ & $114.725$ & $71.479$ \\
  \bottomrule
 \end{tabular}}
\end{table}

At length $255$, the gaps between beam and the ideal bounds are $2.077$ and $2.067$ constraints. At length $511$, the ideal residual through cutoff $38$ is $132.132$, leaving gaps of $7.749$ and $7.969$ constraints. These are bounds at fixed cutoffs. For comparison, the ideal expression at the larger cutoff $72$ gives $86.779$ at length $511$. This is below both cluster-SA means but still above the measured Prange residual of $71.479$. Even perfect decoding through $72$ would therefore be insufficient to match this Prange baseline. No beam performance through that cutoff was measured.

\section{Conclusion}

The low-weight codewords used as redundant parity checks for BH decoding also provide effective cluster moves for classical optimization. On the four configurations studied here, beam-DQI outperforms single-bit simulated annealing, but even perfect decoding at the tested beam cutoffs would be insufficient to match the observed mean residuals of cluster greedy search and Prange.

\medskip
\noindent
\textbf{Acknowledgments:} We thank Martin Bossert for useful discussions and feedback on drafts and Rolando Somma for comments on the manuscript. YB and Tel Aviv University thank Google for research funding. Various AI models were used to help with this project. However, all phases of the research were led and verified by humans and the authors take responsibility for the correctness of the claims.

\begin{appendices}

\section{Rollout-guided BH decoding}
\label{app:beam-decoder}

\subsection{Check weights}

To motivate the weights, consider independent error bits with marginal
probability $r/m$, where $0<r<m/2$ is a chosen operating weight.  Define
\begin{equation}
 \theta=1-\frac{2r}{m}.
 \label{eq:check-correlation-bias}
\end{equation}
Conditioned on $y_i$, the remaining $\omega_b-1$ bits of a check in $S_b$ containing $i$
have even-minus-odd parity bias $\theta^{\omega_b-1}$.  Consequently,
\begin{equation}
 \mathbb E\!\left[d_b-2u_{b,i}(\mathbf y)\mid y_i\right]
 =(1-2y_i)d_b\theta^{\omega_b-1}.
 \label{eq:block-score-expectation}
\end{equation}
If check outcomes are also treated as conditionally independent given $y_i$, the conditional
variance of $d_b-2u_{b,i}(\mathbf y)$ is $d_b(1-\theta^{2(\omega_b-1)})$.  Approximating this variance by
$d_b$ gives a squared signal-to-noise ratio proportional to
\begin{equation}
 \frac{\left(\sum_b\mu_b d_b\theta^{\omega_b-1}\right)^2}
 {\sum_b\mu_b^2d_b}.
 \label{eq:score-snr-ratio}
\end{equation}
Cauchy--Schwarz shows that this surrogate is maximized by
\begin{equation}
 \mu_b\propto\theta^{\omega_b-1}.
 \label{eq:optimal-check-weights}
\end{equation}
The checks overlap, so this calculation motivates a fixed weighting rule
without establishing optimality for the decoder.  The decoder uses fixed weights since the sampled error weight is unavailable to it.  We use uniform
weights for single-weight pools and $(256,6,4)$ for checks of weights
$(32,58,60)$, approximately following \cref{eq:optimal-check-weights} at
$r=34$ and $m=511$.

\subsection{Search and rollout rules}

Write $W_{\mathrm{beam}}$ for the beam width, $b_{\mathrm{beam}}$ for the
number of children per parent, $d_{\mathrm{beam}}$ for the depth cap,
$h_{\mathrm{roll}}$ for the rollout horizon, $P_{\mathrm{pool}}$ for the
number of active coordinates, and $f_{\mathrm{roll}}\in\{1,2,4\}$ for the
maximum number of rollout trajectories.  Let $a_{\mathrm{stop}}$ be the
public estimate-weight threshold for early termination.  This threshold
is independent of the weight of the input error.

Beam expansion ranks coordinates using all check families and their
weights $\mu_b$.  To reduce the cost of the inner rollouts, define
\begin{equation}
 \mu_b^{\mathrm{roll}}=
 \begin{cases}
  0,&20\mu_b\leq\max_c\mu_c,\\
  \mu_b,&20\mu_b>\max_c\mu_c.
 \end{cases}
 \label{eq:rollout-check-weights}
\end{equation}
Let $U_{\mathrm{roll}}$ and $\Delta_i^{\mathrm{roll}}$ denote
\cref{eq:weighted-syndrome-weight,eq:weighted-score} with these multipliers.
Only weight-$32$ checks contribute to the inner rollouts for
$S_{\mathrm{full}}$.  The full syndrome is maintained throughout.

Each search pass first tries one greedy trajectory from the zero estimate,
using all coordinates for at most $a_{\mathrm{stop}}$ steps before any greedy continuation.  Unless it stops early, it then
evaluates the $\min(m,\max(W_{\mathrm{beam}},32))$ initial single-bit
estimates with smallest full-check scores and retains up to
$W_{\mathrm{beam}}$ estimates.  At each subsequent depth, each parent
supplies at most $b_{\mathrm{beam}}$ children, and its
$\min(m,P_{\mathrm{pool}})$ best full-score coordinates form the active
pool for their rollouts.  Duplicate child estimates are merged before
evaluation.  The next beam contains the $W_{\mathrm{beam}}$ children with
smallest rollout scores.

A child at depth $d$ receives up to $\max(5,h_{\mathrm{roll}}-d)$ rollout
steps within its parent's active pool.  Initially, the best two allowed
coordinates define two trajectories, or the best two choices on each of
the first two steps define four trajectories.  Thereafter each trajectory
is greedy.  The fork count is $f_{\mathrm{roll}}$ through depth $5$, at
most two through depth $8$, and one at greater depths.  If only one first
choice is available, a single trajectory is used.

Write $U_t=U_{\mathrm{roll}}(\mathbf y+\widehat{\mathbf y}_t)$ along a
rollout.  Suppose step $t$ flips coordinate $i_t$.  The ranking statistic is
\begin{equation}
 M_{\mathrm{roll}}=
 \min_{t\,\text{evaluated}}
 \left[U_t+2\Delta_{i_t}^{\mathrm{roll}}
       (\mathbf y+\widehat{\mathbf y}_{t-1})\right].
 \label{eq:rollout-objective}
\end{equation}
This uses the score of the flip just executed to extrapolate a further
decrease.  It evaluates no additional two-flip search.  An estimate with
zero full residual syndrome receives priority.  The search also retains
the smallest $U_t$ and its associated estimate along each trajectory. For four trajectories, both minima start at the second flip.

The following fixed thresholds govern reversal and continuation.  They
are multiplied by
\begin{equation}
 \frac{\sigma_{\mathrm{roll}}}{\sqrt{9440}},
 \qquad
 \sigma_{\mathrm{roll}}^2=
 \frac1m\sum_{i=1}^{m}\sum_b
       (\mu_b^{\mathrm{roll}})^2d_{b,i},
 \label{eq:rollout-threshold-scale}
\end{equation}
and rounded to the nearest integer.  In the full pass, an already-flipped
coordinate is eligible to be reversed when its rollout score is below
$-75$ during beam expansion or $-85$ during a rollout.  The smaller pass
does not reverse coordinates in these steps.  Unless its final estimate duplicates an earlier one, a rollout receives a further
greedy continuation if its minimum check count has decreased from the
root by more than $650$, or its last greedy rollout-step score is below
$-155$.  The corresponding thresholds for the smaller pass are $1050$
and $-250$.  The continuation restores the retained minimum-check-count estimate if
its count is strictly below the current count, then uses all coordinates.  It makes at most
$\max(36,a_{\mathrm{stop}})$ further flips, requires a negative score,
and stops when the score exceeds $-55$ after six flips or $-100$ after
nine flips.  Reversal is unrestricted during this strictly descending
continuation.

In the full pass, up to $256$ intermediate estimates whose check counts
decreased from the root by more than $280$ are retained.  After the main
beam search, these estimates are deduplicated, the best
$W_{\mathrm{beam}}$ by check count are re-evaluated using rollout depth
parameter $5$, and the beam receives three further expansion steps with
depth parameters $6,7,8$.  All thresholds in this paragraph use the same
scale in \cref{eq:rollout-threshold-scale}.

Every encountered estimate with $\boldsymbol\tau=\mathbf0$ is recorded.
The smallest Hamming weight is preferred, with a fixed bit-string order
breaking ties.  Finding one of weight at most $a_{\mathrm{stop}}$ ends
the search early.  If the search finishes with a heavier syndrome-valid
estimate, that estimate is returned.  If neither pass finds any
syndrome-valid estimate, serial BH decoding starts again
from the original syndrome, using the full multipliers $\mu_b$ and round
budget $T$.  Exact recovery is assessed separately by comparison with the
sampled error.

\subsection{Presets and computational bound}

All four configurations use $b_{\mathrm{beam}}=12$ and
$f_{\mathrm{roll}}=4$ in the full pass, with coordinate reversals and
the three-step continuation enabled.  The remaining parameters are
given in \cref{tab:beam-presets}.  Before this pass, the decoder runs a
smaller pass with $W_{\mathrm{beam}}=96$, $b_{\mathrm{beam}}=12$,
two forks, depth cap $\max(6,d_{\mathrm{beam}}-1)$, and horizon
$\max(8,h_{\mathrm{roll}}-1)$.  Its active-pool size is unchanged and
it omits the final three-step continuation.

\begin{table}[ht]
 \centering
 \caption{Full-pass parameters and serial-fallback budgets for the recorded
 beam-decoder data. The serial fallback for $S_{48}$ uses a larger budget
 than the separate serial-decoder reference.}
 \label{tab:beam-presets}
 \small
 \begin{tabular}{lrrrrrr}
  \toprule
  Pool & $W_{\mathrm{beam}}$ & $d_{\mathrm{beam}}$ &
  $h_{\mathrm{roll}}$ & $P_{\mathrm{pool}}$ & $a_{\mathrm{stop}}$ & $T$\\
  \midrule
  $S_{20}$ &112&10&16&56&37&64\\
  $S_{48}$ &112&7&9&56&17&128\\
  $S_{32}$ &96&10&16&72&39&128\\
  $S_{\mathrm{full}}$ &96&10&16&72&39&128\\
  \bottomrule
 \end{tabular}
\end{table}

The search performs at most two passes.  With the widths, depths, active
pool size, fork count, and retained-intermediate-estimate cap fixed, the
number of rollouts is bounded independently of $m$ and $L$.  Each rollout
has a fixed initial horizon and at most $O(m)$ continuation steps when
$a_{\mathrm{stop}}\leq m+1$.  A direct dense implementation can recompute
all check scores and update the syndrome within $O(mL+m^2)$ elementary
operations per step.  Including syndrome lifting, coordinate sorting,
and the serial fallback gives the conservative bound
\begin{equation}
 O\!\left((m+T)(mL+m^2)\right)
 =O(m^2L+m^3)\qquad\text{when }T=O(m),
 \label{eq:beam-polynomial-bound}
\end{equation}
with $O(mL+m^2)$ storage for fixed search caps.  The scores use
$O(\log(mL+2))$ bits for the fixed integer multipliers above; accounting
for their bit cost adds at most a logarithmic factor.  This bound treats
the supplied check pool and its witnesses as input and excludes their
construction.  It is a classical decoding bound, without a quantum
gate-count estimate.

\section{Derivation and Estimation Details for Decoder-Aware DQI}
\label{app:imperfect-decoding}

\subsection{DQI state preparation and decoder postselection}
\label{subsec:dqi-procedure}

For completeness, we summarize the part of DQI relevant to decoder postselection. Let $P$ be a degree-$\ell$ polynomial with coefficient vector $\mathbf{w}=(w_0,\ldots,w_\ell)^T$ in the elementary-symmetric basis used in \cite{JordanEtAl2025DQI}. Up to normalization, DQI first prepares
\begin{equation}
 \sum_{k=0}^{\ell}\frac{w_k}{\sqrt{N_k}}
 \sum_{\substack{\mathbf{y}\in\mathbb F_2^m\\|\mathbf{y}|=k}}
 (-1)^{\mathbf{v}\cdot\mathbf{y}}
 |k\rangle|\mathbf{y}\rangle|B^T\mathbf{y}\rangle.
 \label{eq:dqi-predecode-state}
\end{equation}
A reversible implementation of the decoder is applied to the syndrome register, and its output is used to erase the registers containing $\mathbf{y}$ and $k$. Those registers are then postselected on the all-zero state. A branch indexed by $\mathbf{y}$ survives precisely when $\operatorname{Dec}(B^T\mathbf{y})=\mathbf{y}$. Conditioned on successful postselection, the remaining unnormalized state is
\begin{equation}
 |\widetilde P_D(f)\rangle
 =\sum_{k=0}^{\ell}\frac{w_k}{\sqrt{N_k}}
 \sum_{\mathbf{y}\in D_k}(-1)^{\mathbf{v}\cdot \mathbf{y}}|B^T\mathbf{y}\rangle.
 \label{eq:imperfect-dqi-state}
\end{equation}
Finally, an $n$-qubit Hadamard transform is applied to the syndrome register and that register is measured to obtain an assignment $\mathbf{x}$. The DQI values in Table~\ref{tab:method-comparison} estimate the mean residuals in this conditional output distribution. If $\sum_{k=0}^{\ell}w_k^2=1$, the probability that the postselection succeeds is $\mathbf{w}^TQ_D^{(m,\ell)}\mathbf{w}$, as stated in Theorem~\ref{thm:decoder-aware-dqi}. For a perfect decoder through radius $\ell$, every branch in \eqref{eq:dqi-predecode-state} survives.

\subsection{Proof of Theorem~\ref{thm:decoder-aware-dqi}}
\label{subsec:decoder-aware-proof}

For the derivation, it is convenient to use the signed objective employed in the original DQI analysis \cite{JordanEtAl2025DQI}:
\begin{equation}
 f(\mathbf{x})=\sum_{i=1}^m(-1)^{v_i+\mathbf{b}_i\cdot \mathbf{x}}.
 \label{eq:signed-objective}
\end{equation}
A satisfied constraint contributes $+1$ to \eqref{eq:signed-objective}, while an unsatisfied constraint contributes $-1$. Therefore the residual-weight objective used in the main text is related to $f$ by
\begin{equation}
 |B\mathbf{x}-\mathbf{v}|=\frac{m-f(\mathbf{x})}{2}.
 \label{eq:energy}
\end{equation}

\begin{proof}
For a deterministic decoder, two distinct correctly decoded errors cannot have the same syndrome. Otherwise the same syndrome would have to be decoded to two different outputs. Hence the basis states inside the double sum in \eqref{eq:imperfect-dqi-state} are mutually orthogonal. Taking the squared norm of \eqref{eq:imperfect-dqi-state} gives
\begin{equation}
 \langle\widetilde P_D(f)|\widetilde P_D(f)\rangle
 =\sum_{k=0}^{\ell}w_k^2\frac{|D_k|}{N_k}
 =\mathbf{w}^TQ_D^{(m,\ell)}\mathbf{w},
 \label{eq:imperfect-state-norm}
\end{equation}
where the second equality uses \eqref{eq:shell-success} and \eqref{eq:Q-matrix}.

The decoder-dependent coefficient-space matrix entering the unnormalized signed-objective expectation, derived in \cite{JordanEtAl2025DQI}, has entries
\begin{equation}
 \overline A_{k,k'}^{(m,\ell,D)}(\mathbf{v})
 =\frac{1}{\sqrt{N_kN_{k'}}}
 \sum_{i=1}^m
 \sum_{\substack{\mathbf{y}\in D_k,\ \mathbf{y}'\in D_{k'}\\B^T(\mathbf{y}+\mathbf{y}'+\mathbf{e}_i)=\mathbf{0}}}
 (-1)^{v_i+\mathbf{v}\cdot(\mathbf{y}+\mathbf{y}')},
 \label{eq:original-decoder-matrix}
\end{equation}
where $\mathbf{e}_i$ is the $i$th standard basis vector. Since $v_i=\mathbf{v}\cdot \mathbf{e}_i$, the phase in \eqref{eq:original-decoder-matrix} is
\begin{equation}
 (-1)^{v_i+\mathbf{v}\cdot(\mathbf{y}+\mathbf{y}')}
 =(-1)^{\mathbf{v}\cdot(\mathbf{e}_i+\mathbf{y}+\mathbf{y}')}.
 \label{eq:phase-rewrite}
\end{equation}
For every $\mathbf{z}\in\mathbb{F}_2^m$, character orthogonality gives
\begin{equation}
 \frac{1}{2^m}\sum_{\mathbf{v}\in\mathbb{F}_2^m}(-1)^{\mathbf{v}\cdot \mathbf{z}}
 =\begin{cases}
 1, & \mathbf{z}=\mathbf{0},\\
 0, & \mathbf{z}\ne\mathbf{0}.
 \end{cases}
 \label{eq:character-orthogonality}
\end{equation}
Substituting \eqref{eq:phase-rewrite} into \eqref{eq:original-decoder-matrix} and applying \eqref{eq:character-orthogonality}, a term survives the average over $\mathbf{v}$ only when
\begin{equation}
 \mathbf{y}+\mathbf{y}'=\mathbf{e}_i.
 \label{eq:adjacency-condition}
\end{equation}
Condition \eqref{eq:adjacency-condition} says that $\mathbf{y}$ and $\mathbf{y}'$ differ in exactly one coordinate. Hence their weights differ by one. When $k'=k+1$, the surviving terms are precisely those counted by $a_k$ in \eqref{eq:adjacent-correct-count}. Therefore
\begin{equation}
 \mathbb{E}_{\mathbf{v}}\overline A^{(m,\ell,D)}(\mathbf{v})=A_D^{(m,\ell)},
 \label{eq:averaged-matrix}
\end{equation}
where $A_D^{(m,\ell)}$ is defined in \eqref{eq:decoder-matrix}.

The denominator in \eqref{eq:imperfect-state-norm} does not depend on $\mathbf{v}$. Dividing the averaged signed-objective numerator $\mathbf{w}^TA_D^{(m,\ell)}\mathbf{w}$ by that denominator gives
\begin{equation}
 \mathbb{E}_{\mathbf{v}}\langle f\rangle_D
 =\frac{\mathbf{w}^TA_D^{(m,\ell)}\mathbf{w}}
 {\mathbf{w}^TQ_D^{(m,\ell)}\mathbf{w}}.
 \label{eq:decoder-rayleigh}
\end{equation}
Substituting \eqref{eq:decoder-rayleigh} into \eqref{eq:energy} proves the fixed-coefficient residual formula \eqref{eq:decoder-fixed-energy}. Maximizing the generalized Rayleigh quotient in \eqref{eq:decoder-rayleigh} gives \eqref{eq:generalized-eigenproblem}. Substituting
\begin{equation}
 \mathbf{z}=\left(Q_D^{(m,\ell)}\right)^{1/2}\mathbf{w}
 \label{eq:generalized-substitution}
\end{equation}
converts it to the ordinary Rayleigh quotient of the matrix in \eqref{eq:normalized-decoder-matrix}. Its maximum is $\lambda_{\max}(\widetilde A_D^{(m,\ell)})$. Substituting this optimized signed objective into \eqref{eq:energy} proves \eqref{eq:decoder-aware-energy}.
\end{proof}

\subsection{Coherence bound and the insufficiency of shellwise word-error rates}
\label{subsec:coherence}

Using the binomial identity
\begin{equation}
 N_k(m-k)=N_{k+1}(k+1),
 \label{eq:binomial-edge-identity}
\end{equation}
for $q_kq_{k+1}>0$ we can define the normalized adjacent-shell coherence
\begin{equation}
 \eta_k
 =\frac{a_k}{\sqrt{(m-k)(k+1)|D_k||D_{k+1}|}}
 =\frac{p_k}{\sqrt{q_kq_{k+1}}}.
 \label{eq:eta-definition}
\end{equation}
The off-diagonal entries of the normalized decoder-aware matrix are then
\begin{equation}
 \left(\widetilde A_D^{(m,\ell)}\right)_{k,k+1}
 =\eta_k\sqrt{(k+1)(m-k)}.
 \label{eq:eta-coupling}
\end{equation}
We next prove the following.

\begin{lemma}[Coherence bound]
\label{lem:eta-bound}
For every deterministic decoder and every $k$ for which $D_k$ and $D_{k+1}$ are nonempty, we have
\begin{equation}
 0\leq\eta_k\leq1.
 \label{eq:eta-bound}
\end{equation}
The perfect decoder has $\eta_k=1$ for every $0\leq k<\ell$.
\end{lemma}

\begin{proof}
Let $H_k$ be the incidence matrix between the full weight-$k$ and weight-$(k+1)$ Hamming shells: $(H_k)_{\mathbf{y},\mathbf{y}'}=1$ when $\mathbf{y}'=\mathbf{y}+\mathbf{e}_i$ for some zero coordinate $i$ of $\mathbf{y}$, and zero otherwise. Every row of $H_k$ has $m-k$ ones, and every column has $k+1$ ones. Hence
\begin{equation}
 \|H_k\|_2
 \leq\sqrt{\|H_k\|_1\|H_k\|_\infty}
 =\sqrt{(k+1)(m-k)}.
 \label{eq:incidence-norm-bound}
\end{equation}
Let $\mathbf{1}_{D_k}$ and $\mathbf{1}_{D_{k+1}}$ be the indicator vectors of the two correctable sets. By definition \eqref{eq:adjacent-correct-count},
\begin{equation}
 a_k=\mathbf{1}_{D_k}^TH_k\mathbf{1}_{D_{k+1}}.
 \label{eq:adjacency-bilinear}
\end{equation}
Applying Cauchy--Schwarz and then \eqref{eq:incidence-norm-bound} to \eqref{eq:adjacency-bilinear} gives
\begin{equation}
 a_k
 \leq\sqrt{|D_k|}\,\|H_k\|_2\,\sqrt{|D_{k+1}|}
 \leq\sqrt{(m-k)(k+1)|D_k||D_{k+1}|}.
 \label{eq:adjacency-upper-bound}
\end{equation}
Dividing \eqref{eq:adjacency-upper-bound} by the denominator in \eqref{eq:eta-definition} proves the upper bound in \eqref{eq:eta-bound}; nonnegativity is immediate. For the perfect decoder, $D_k$ and $D_{k+1}$ are the complete shells, so $a_k=N_k(m-k)$. Substituting this value and \eqref{eq:binomial-edge-identity} into \eqref{eq:eta-definition} gives $\eta_k=1$.
\end{proof}

The shellwise success probabilities do not determine the adjacency geometry. The values $q_k$ and $q_{k+1}$ specify only the cardinalities of $D_k$ and $D_{k+1}$, whereas $a_k$ depends on how those sets are arranged in the Hamming graph; subsets of fixed cardinalities can induce different numbers of edges. Taking $B$ to be the identity matrix makes every syndrome unique, so such choices can be realized as correctable sets of deterministic decoders. Consequently, decoders with identical shellwise success probabilities can have different values of $a_k$, different couplings in \eqref{eq:eta-coupling}, and different DQI objective values.

\subsection{Nested-path sampling and uncertainty}
\label{subsec:black-box-estimation}

We first justify the nested-path estimates in Subsection~\ref{subsec:dqi-estimation-methods}. For a uniformly random permutation $\pi$ of the $m$ coordinates, every specified weight-$k$ prefix set occurs in exactly $k!(m-k)!$ permutations. Hence $\mathbf{y}_{j,k}$ in \eqref{eq:nested-hamming-path} is uniform on shell $k$. Similarly, every specified directed edge $(S,S\cup\{i\})$ from shell $k$ to shell $k+1$ occurs in exactly $k!(m-k-1)!$ permutations, so consecutive prefixes are uniform over the $N_k(m-k)$ directed edges between those shells. It follows that
\begin{align}
 \mathbb{E}[I_{j,k}]&=q_k,
 \label{eq:path-indicator-expectation}\\
 \mathbb{E}[I_{j,k}I_{j,k+1}]&=p_k,
 \label{eq:path-pair-expectation}
\end{align}
and therefore the empirical frequencies in \eqref{eq:q-estimator} and \eqref{eq:p-estimator} are unbiased.

Using \eqref{eq:joint-count-relation} and \eqref{eq:binomial-edge-identity}, the decoder-aware off-diagonal entries can be written directly in terms of $p_k$ as
\begin{equation}
 (A_D^{(m,\ell)})_{k,k+1}
 =p_k\sqrt{(k+1)(m-k)}.
 \label{eq:decoder-matrix-probability-form}
\end{equation}
For any fixed coefficient vector $\mathbf w$, substituting the nested-path estimates gives
\begin{align}
 \mathbf w^T\widehat Q\mathbf w
 &=\frac{1}{N}\sum_{j=1}^{N}\sum_{k=0}^{\ell}w_k^2 I_{j,k},
 \label{eq:path-plugin-denominator}\\
 \mathbf w^T\widehat A\mathbf w
 &=\frac{1}{N}\sum_{j=1}^{N}2\sum_{k=0}^{\ell-1}
 w_kw_{k+1}\sqrt{(k+1)(m-k)}I_{j,k}I_{j,k+1}.
 \label{eq:path-plugin-numerator}
\end{align}
Thus \eqref{eq:evaluation-plugin-residual} is the ordinary plug-in estimate obtained by replacing $q_k$ and $p_k$ in Theorem~\ref{thm:decoder-aware-dqi} by their empirical frequencies. Expressing the numerator and denominator as path averages makes their joint sampling variation explicit.

A single path contributes to every shell and adjacent-shell boundary, so the entries of $\widehat Q$ and $\widehat A$ are correlated. To quantify uncertainty without separately estimating and propagating this covariance matrix, we use a nonparametric task-block bootstrap. For evaluation uncertainty, each bootstrap replicate resamples complete blocks of evaluation paths, recomputes all $\widehat q_k$ and $\widehat p_k$, and repeats the plug-in calculation with the coefficient vector held fixed. The $2.5$ and $97.5$ percentiles of the resulting residuals give the intervals in Table~\ref{tab:dqi-evaluation}. For the coefficient-selection stability diagnostic in Table~\ref{tab:dqi-selection-stability}, we instead resample the selection blocks, solve a new generalized eigenvalue problem in each replicate, and score every refitted vector on the unchanged evaluation sample. The first calculation measures uncertainty in the reported performance of a fixed polynomial; the second tests whether finite selection data materially affect which polynomial is chosen. For beam decoding, each configuration has only $32$ independent evaluation paths, so the bootstrap cannot capture failures that do not occur in those paths.

\begin{table}[H]
 \centering
 \caption{Numbers of nested paths used to select and independently evaluate each decoder-adapted polynomial.}
 \label{tab:dqi-sampling}
 \scriptsize
 \resizebox{\linewidth}{!}{%
 \begin{tabular}{llrr}
  \toprule
  Configuration & Decoder & Coefficient-selection paths & Independent evaluation paths \\
  \midrule
  $C^\perp=[255,91,\geq51]$ & Rollout-beam BH & $32$ & $32$ \\
   & Serial BH & $32{,}768$ & $65{,}536$ \\
  \addlinespace[2pt]
  $C^\perp=[255,163,\geq25]$ & Rollout-beam BH & $32$ & $32$ \\
   & Serial BH & $32{,}768$ & $65{,}536$ \\
  \addlinespace[2pt]
  $C^\perp=[511,184,\geq91]$ (weight-32 checks) & Rollout-beam BH & $32$ & $32$ \\
   & Serial BH & $4{,}096$ & $65{,}536$ \\
  \addlinespace[2pt]
  $C^\perp=[511,184,\geq91]$ (full capped checks) & Rollout-beam BH & $32$ & $32$ \\
   & Serial BH & $4{,}096$ & $65{,}536$ \\
  \bottomrule
 \end{tabular}}
\end{table}

\section{Proof of the Perfect-Decoder Bound}
\label{app:perfect-decoder-bound}

\begin{proof}[Proof of Proposition~\ref{prop:perfect-decoder-benchmark}]
Let $\widehat A_D^{(m,\ell)}$ be the $(\ell+1)\times(\ell+1)$ matrix obtained by embedding the restricted matrix $\widetilde A_D^{(m,\ell)}$ from \eqref{eq:normalized-decoder-matrix} and inserting zero rows and columns for shells with $q_k=0$. This embedding does not change the nonzero eigenvalues, so
\begin{equation}
 \lambda_{\max}(\widehat A_D^{(m,\ell)})
 =\lambda_{\max}(\widetilde A_D^{(m,\ell)}).
 \label{eq:embedded-decoder-eigenvalue}
\end{equation}
By Lemma~\ref{lem:eta-bound}, every off-diagonal entry of $\widehat A_D^{(m,\ell)}$ is between zero and the corresponding perfect-decoder entry in \eqref{eq:ideal-dqi-matrix}. Both matrices are symmetric and entrywise nonnegative. The Perron--Frobenius theorem therefore supplies a nonnegative unit eigenvector $\mathbf{z}$ of $\widehat A_D^{(m,\ell)}$ with eigenvalue $\lambda_{\max}(\widehat A_D^{(m,\ell)})$. Entrywise domination gives
\begin{equation}
 \mathbf{z}^T\widehat A_D^{(m,\ell)}\mathbf{z}
 \leq \mathbf{z}^TA^{(m,\ell,0)}\mathbf{z}
 \leq\lambda_{\max}(A^{(m,\ell,0)}).
 \label{eq:perfect-upper-bound-proof}
\end{equation}
The left side of \eqref{eq:perfect-upper-bound-proof} is $\lambda_{\max}(\widehat A_D^{(m,\ell)})$. Combining \eqref{eq:embedded-decoder-eigenvalue} and \eqref{eq:perfect-upper-bound-proof}, then substituting the resulting eigenvalue inequality into \eqref{eq:decoder-aware-energy} and comparing with \eqref{eq:ideal-dqi-energy}, proves \eqref{eq:perfect-decoder-benchmark}.

To prove \eqref{eq:ideal-monotonicity}, let $\mathbf{z}\in\mathbb{R}^{\ell+1}$ be a unit eigenvector attaining $\lambda_{\max}(A^{(m,\ell,0)})$, and extend it by one zero coordinate to $\mathbf{z}'=(\mathbf{z},0)\in\mathbb{R}^{\ell+2}$. Direct substitution into \eqref{eq:ideal-dqi-matrix} gives
\begin{equation}
 (\mathbf{z}')^T A^{(m,\ell+1,0)}\mathbf{z}'
 =\mathbf{z}^T A^{(m,\ell,0)}\mathbf{z}
 =\lambda_{\max}(A^{(m,\ell,0)}).
 \label{eq:ideal-monotonicity-rayleigh}
\end{equation}
The variational characterization of the largest eigenvalue applied to the left side of \eqref{eq:ideal-monotonicity-rayleigh} gives
\begin{equation}
 \lambda_{\max}(A^{(m,\ell+1,0)})
 \geq\lambda_{\max}(A^{(m,\ell,0)}).
 \label{eq:ideal-eigenvalue-monotonicity}
\end{equation}
Substituting \eqref{eq:ideal-eigenvalue-monotonicity} into \eqref{eq:ideal-dqi-energy} proves \eqref{eq:ideal-monotonicity}.
\end{proof}

\end{appendices}

\bibliography{references}

@article{JordanEtAl2025DQI,
  author  = {Jordan, Stephen P. and Shutty, Noah and Wootters, Mary and Zalcman, Adam and Schmidhuber, Alexander and King, Robbie and Isakov, Sergei V. and Khattar, Tanuj and Babbush, Ryan},
  title   = {Optimization by Decoded Quantum Interferometry},
  journal = {Nature},
  year    = {2025},
  volume  = {646},
  number  = {8086},
  pages   = {831--836},
  doi     = {10.1038/s41586-025-09527-5},
  url     = {https://doi.org/10.1038/s41586-025-09527-5}
}

@article{BossertHergert1986,
  author  = {Bossert, Martin and Hergert, Ferdinand},
  title   = {Hard- and Soft-Decision Decoding Beyond the Half Minimum Distance---An Algorithm for Linear Codes},
  journal = {IEEE Transactions on Information Theory},
  year    = {1986},
  volume  = {32},
  number  = {5},
  pages   = {709--714},
  doi     = {10.1109/TIT.1986.1057216},
  url     = {https://doi.org/10.1109/TIT.1986.1057216}
}

@article{BossertSchulzBitzer2022,
  author  = {Bossert, Martin and Schulz, Rebekka and Bitzer, Sebastian},
  title   = {On Hard and Soft Decision Decoding of {BCH} Codes},
  journal = {IEEE Transactions on Information Theory},
  year    = {2022},
  volume  = {68},
  number  = {11},
  pages   = {7107--7124},
  doi     = {10.1109/TIT.2022.3184168},
  url     = {https://doi.org/10.1109/TIT.2022.3184168}
}

@book{MacWilliamsSloane1977,
  author    = {MacWilliams, Florence Jessie and Sloane, Neil James Alexander},
  title     = {The Theory of Error-Correcting Codes},
  publisher = {North-Holland Publishing Company},
  address   = {Amsterdam},
  year      = {1977},
  series    = {North-Holland Mathematical Library},
  volume    = {16},
  isbn      = {0-444-85009-0, 0-444-85010-4}
}

@inproceedings{Stern1989,
  author    = {Stern, Jacques},
  title     = {A Method for Finding Codewords of Small Weight},
  booktitle = {Coding Theory and Applications},
  editor    = {Cohen, G{\'e}rard D. and Wolfmann, Jacques},
  series    = {Lecture Notes in Computer Science},
  volume    = {388},
  pages     = {106--113},
  publisher = {Springer},
  address   = {Berlin, Heidelberg},
  year      = {1989},
  doi       = {10.1007/BFb0019850},
  url       = {https://doi.org/10.1007/BFb0019850}
}

@article{gao2026hidden,
  title={Weighted Performance Bounds for Decoded Quantum Interferometry with Imperfect Decoding},
  author={Gao, Maoxin and Chang, Yan and Huang, Wei and Yan, Lili and Gou, Zhijian and Xu, Bingjie},
  journal={arXiv:2604.15025},
  year={2026},
  note={Version 3},
  url={https://arxiv.org/abs/2604.15025v3}
}

@article{BertsekasTsitsiklisWu1997,
  author = {Bertsekas, Dimitri P. and Tsitsiklis, John N. and Wu, Cynara},
  title = {Rollout Algorithms for Combinatorial Optimization},
  journal = {Journal of Heuristics},
  volume = {3},
  pages = {245--262},
  year = {1997},
  doi = {10.1023/A:1009635226865},
  url = {https://www.mit.edu/~jnt/Papers/J066-97-rollout.pdf}
}

@article{YeWeckerDelfosse2025,
  author = {Ye, Min and Wecker, Dave and Delfosse, Nicolas},
  title = {Beam Search Decoder for Quantum {LDPC} Codes},
  journal = {arXiv:2512.07057},
  year = {2025},
  url = {https://arxiv.org/abs/2512.07057}
}

@article{Prange1962,
  author = {Prange, Eugene},
  title = {The Use of Information Sets in Decoding Cyclic Codes},
  journal = {IRE Transactions on Information Theory},
  volume = {8},
  number = {5},
  pages = {5--9},
  year = {1962},
  doi = {10.1109/TIT.1962.1057777},
  url = {https://doi.org/10.1109/TIT.1962.1057777}
}

\end{document}